\documentclass{raa}            

\usepackage{graphicx,times}             
\usepackage{natbib}
\usepackage{amssymb,amsmath}
\bibpunct{(}{)}{;}{a}{}{,}

\usepackage[pagebackref=true]{hyperref}

\begin{document}

  \title{Numerical simulation of a high-contrast imaging coronagraph based on pupil apodization and phase corrections
}

   \volnopage{Vol.0 (202x) No.0, 000--000}      
   \setcounter{page}{1}          

   \author{Xiang-Peng Chen 
      \inst{1,2,3,4}
   \and Jiang-Pei Dou
      \inst{2,3,*}\footnotetext{$*$Corresponding Author, email address: jpdou@niaot.ac.cn.}\footnotetext{The author contributed equally to this work.}
   \and Zhong-Hua Lv
      \inst{2,3}
   \and Long-Lu Wang
      \inst{1}
   }


   \institute{College of Electronic and Optical Engineering \& College of Flexible Electronics (Future Technology), Nanjing University
   	of Posts and Telecommunications, Nanjing 210023, China; \\
        \and
             Nanjing Institute of Astronomical Optics \& Technology, Chinese Academy of Sciences, Nanjing 210042, China; \\
        \and
             Chinese Academy of Sciences Key Laboratory of Astronomical Optics \& Technology, Nanjing Institute of Astronomical
             Optics \& Technology, Nanjing 210042, China
             \\
        \and
             University of Chinese Academy of Sciences, Beijing 100049, China\\   
\vs\no
   {\small Received 202x month day; accepted 202x month day}}

\abstract{High-contrast imaging coronagraph plays a significant role in the direct detection of exoplanets. 
We propose a robust technique based on pupil apodization and phase corrections for high-contrast imaging of Earth mass to Jupiter mass planets and achieve contrast on the order of $10^{-9}$ with a 5\% wavelength bandwidth and wavefront aberrations from actual coronagraph.
We employ a 48-ring circular step-transmission apodized pupil for pupil apodization. 
By constraining the difference in neighboring band transmittance to make the transmittance curve smooth, we overcome the manufacturing process difficulties caused by the sharp transmittance jumps in traditional schemes, thereby ensuring processing accuracy.
The wavefront phase correction is achieved by using a 32 by 32 deformable mirror.
Pupil apodization and phase correction are optimized by using the sequential quadratic programming algorithm to minimize energy within the working area in the focal plane.
The average imaging contrast reach the order of $10^{-9}$ under ideal monochromatic conditions, which degrades to $10^{-4}$ due to 5\% bandwidth and wavefront aberrations. After optimization, it can be restored to $10^{-9}$.
This technique validates the feasibility and robustness for achieving high contrast under practical engineering conditions, supporting its potential application for future research on the detection and characterization of Earth-like exoplanet.
}

   \authorrunning{X.-P. Chen, J.-P. Dou, Z.-H. Lv \& L.-L. Wang }            
   \titlerunning{A high-contrast imaging coronagraph}  

   \maketitle
 
%
%
\section{Introduction}           
\label{sect:intro}

The exploration of exoplanets has became an important field in astronomical research.
As of October 2025, more than 7,000 exoplanets have been discovered. 
In terms of the methods for detecting exoplanets, they can be broadly classified into two types, indirect detection methods and direct imaging methods. 
Indirect detection includes lots of measures such as transit, radial velocity, photometry, microlensing and etc (\citealt{WOS:001572907500001,WOS:001510749300001,yg01-1,2011ExA....30...59G,2020A&A...638A.117P,2022A&A...665A.136P,2024A&A...686A..54G}). 
Direct imaging of exoplanets can obtain the mass, effective temperature and orbital parameters of the planets. 
Through imaging spectral analysis, information such as the cloud features and the metallicity distribution of planets can be captured, providing comprehensive observational data for revealing the formation and dynamic evolution mechanisms of planetary systems (\citealt{WOS:001587444900001,WOS:001581836800001,2021JATIS...7d5001B,2015PASP..127..633B,2015ApJ...798...68G,2025AJ....169....6G}). 
Direct imaging of exoplanets remains extremely challenging (\citealt{WOS:000657381900001, WOS:000388743800014}). 
In the visible wavelength, the contrast between earth-like exoplanets and their host stars could typically reach $10^{-9}$ - $10^{-10}$. 
Additionally, due to the diffraction of stellar light at the aperture of a telescope, the faint light reflected by the planet is contaminated by the signal of the host star. 
The coronagraph can suppress the strong light from the host star, and create a high-contrast dark region enabling the direct imaging of the planet. 

In the 1930s, Bernard Lyot designed and manufactured the world's first solar coronagraph (\citealt{WOS:000188268900052}), he used the instrument to achieve a routine observation of the solar corona during non-solar eclipses. The stellar coronagraph has extensively proposed and developed with the explosive demand for the direct detection of exoplanet, with a contrast on the order of $10^{-10}$. The four-quadrant phase-mask coronagraph divides the focal plane mask into four quadrants (\citealt{WOS:000090058700010}), causing destructive interference of stellar light. The phase-induced amplitude apodization coronagraph could preserve both high system throughput and the angular resolution of the unobstructed aperture (\citealt{WOS:000183081300040}). Annular groove phase mask coronagraph has the advantages of no observation dead zone and wide-band quasi-achromatic aberration (\citealt{WOS:000233239000059}). Despite the high theoretical performance of these coronagraphs, they are often highly sensitive to the central obscuration of the telescope and entail significant manufacturing complexity and cost.

In contrast, the pupil-modulation coronagraph is widely applicable due to its ability to process any aperture features (\citealt{WOS:000372302800062}). 
A linear elliptic function is proposed to adjust the transmittance distribution of the pupil to achieve amplitude modulation of the incident light (\citealt{WOS:000176561500037}).
Not long after, binary filters with transmission values of 0 or 1 was proposed (\citealt{WOS:000180282700048}), which can ease manufacturing tolerances. 
Ren \& Zhu firstly proposed the step-transmission-filter based coronagraph to increase the transmission precision and release the manufacturing difficulty(\citealt{WOS:000250228500009}). 
They achieved an imaging contrast better than $10^{-10}$ in theory at an inner working angular (IWA) distance of 2-3 $\lambda$/D , and processed them to prove the feasibility. 
Dou et al. have successfully manufactured and developed the coronagraph based on step-transmission filters with finite steps, where the transmittance is uniform within each step. 
Then a circular shaped step-transmission filter was proposed and manufactured for the direct imaging of Jupiter-like exoplanets with ground-based telescopes, which has delivered a contrast on the order of $10^{-6.5}$ at IWA of 5 $\lambda$/D (\citealt{WOS:000275349700010,WOS:000277175800009}). 

A wavefront sensing algorithm based on three focal plane images was suggested to address the challenge of wavefront sensing and correction (\citealt{WOS:000267593300020}), which reconstructed the system's wavefront error by introducing specific phase configurations and extra amplitude modulation on a deformable mirror and achieved high-contrast imaging. 
To improve measurement precision for large static wavefront errors (\citealt{WOS:000287644700008}), an iterative optimization algorithm based on a single focal plane PSF image was subsequently proposed. 
Ren et al. further introduced Stochastic Parallel Gradient Descent (SPGD) algorithm in experiment and verified the feasibility (\citealt{WOS:000302139500006}). 
Dou conducted an experiment with SPGD algorithm in the laboratory and obtained clear image (\citealt{2014SPIE.9147E..8OD}). He achieved a contrast of $10^{-6}$ at a close working angle distance of approximately 6.2 $\lambda$/D from the star.
Ren and Dou et al. at also proposed an image rotation and subtraction (O-IRS) algorithm that suppressed speckle noise in high-contrast imaging (\citealt{WOS:000305912700006,WOS:000351834700012}), solving the planet self-subtraction issue of traditional algorithms at small angular separations. 
Ren et al. proposed the Global Optimization-based Reference Star Diffraction Imaging, providing a scheme of small IWA and high observation efficiency for exoplanet detection (\citealt{WOS:000648997200045}).

Dou et al. proposed and applied the liquid crystal spatial light modulator (SLM) to their coronagraph, which solve additional diffraction cause by segmented mirror configuration (\citealt{2024AstTI...1..166D}). 
While Shen and Dou proposed finite-band filters combined with deformable mirrors (DM) to correct the phase to reach $10^{-10}$ contrast in the full 360° area (\citealt{Shen...2020}), while most existing studies on visible light bandwidth are limited to hybrid coronagraphs (\citealt{WOS:000326605000013,WOS:000797692200001,WOS:001491993200001}). 
However, the pupil’s transmittance of each step varies too much, making it difficult to manufacture. 
We need an optimization scheme specifically for pupil-modulation coronagraphs that can maintain high contrast across a specific bandwidth while pay attention to manufacturing constraints. 

A high contrast imaging scheme based on pupil modulation and phase correction is proposed to resolve the specific bandwidth of pupil modulation coronagraph in the visible band. 
This scheme optimizes the amplitude and phase in different regions by using a Sequential Quadratic Programming (SQP) algorithm. 
It controls the pupil's amplitude and wavefront through feedback from the system's point spread function (PSF) to achieve high imaging contrast while ensuring smooth changes in the transmittance rate between neighboring steps of the filter. 
Numerical simulations have verified that this scheme can achieve an average imaging contrast of $10^{-9}$ at the imaging focal plane under ideal conditions, that is, wavefront aberration-free and monochromatic. 
Even when we introduced wavefront aberrations of realistic coronagraph and the impact of visible light band, it can still maintain an average contrast performance of over $10^{-9}$ and perform a good stability within a 5\% wavelength bandwidth.


\section{PRINCIPLE OF PUPIL APODIZATION CORONAGRAPH}
\label{sect:principle}

To confirm the feasibility of this scheme for coronagraph, we mainly introduce the principles of pupil apodization and phase correction, demonstrate the feasibility of achieving high-contrast imaging through pupil apodization and phase correction, and presents the principle of optimization algorithm, defines the evaluation function of the optimization algorithm which are mainly about the IWA and Outer Working Angle (OWA) of the coronagraph. 
The selection of IWA and OWA determines the size and shape of the target dark area. In this paper, the circular aperture pupil is discussed. 
Due to the axial symmetry of the circular aperture PSF, the diagonal direction of the PSF is selected as the contrast of the imaging area.

\subsection{The Principle of Pupil Apodization and Phase Correction}
\label{sec:The Principle of Pupil Apodization Modulation and Phase Correction} 

The electric field intensity of stellar light on the pupil plane can be expressed  (\citealt{WOS:000754821800001,WOS:000173582000004}), as
\begin{equation}
	E_{\text{pupil}}(u,v) = \mathcal{A}(u,v) \exp\left[i\phi(u,v)\right]
	\label{eq:pupil_field}
\end{equation}
where $\mathcal{A}(u,v)$ and $\phi(u,v)$  are the amplitude function and phase function of the pupil plane. 

In the focal plane of the coronagraph, PSF is represented by the square of the modulus of the Fourier transform of the modulated electric field in the focal plane:
\begin{align}
	I_{\text{PSF}}(x,y) &= \left| \mathcal{F}\bigl[ E_{\text{pupil}}(u,v) \bigr] \right|^2 = \left| \mathcal{F}\bigl[ \mathcal{A}(u,v) e^{i\phi(u,v)} \bigr] \right|^2
	\label{eq:psf_expanded}
\end{align}
where $\mathcal{F}$ denotes the Fourier transform. Adjusting the amplitude $\mathcal{A}(u,v)$ and the phase $\phi(u,v)$ of the pupil plane can jointly modify the PSF distribution to form a dark zone.

\subsection{Principle of the Optimization Algorithm and Selection of Dark Zones}
\label{sec:Principle of the Optimization Algorithm and Selection of Dark Zones}%

The SQP algorithm is selected in this study to control the pupil's amplitude for iterative optimization. This algorithm is used as an optimization method that solving non-linear problems with constraint, it adopts the idea of calculus and transforms complex problems into quadratic programming items. After solving these items, it would get the next optimizing direction of variables. For our high-contrast imaging system, the merit function is smooth and variables need to be constrained, that's the reason why it suitable. The variable update equation is as

Given variables $\mathbf{u} = (u_1, u_2, \dots, u_N)^T$, where $u_i$ is the transmittance of different pupil ring, or is the phase value of each DM unit. The algorithm aims to find a search direction $\mathbf{d}_k$ at iteration $k$. The QP sub-problem is formulated as:
\begin{equation}
	\min_{\mathbf{d} \in \mathbb{R}^N} \nabla J(\mathbf{u}^{(k)})^T \mathbf{d} + \frac{1}{2} \mathbf{d}^T \mathbf{H}_k \mathbf{d}
	\label{eq:qp_subproblem}
\end{equation}
with the constraint:
\begin{equation}
	\mathbf{b}_{lb} \le \mathbf{u}^{(k)} + \mathbf{d} \le \mathbf{b}_{ub}
\end{equation}

where $\nabla J(\mathbf{u}^{(k)})$ is the gradient of the merit function that evaluated by the current value of variables, and $\mathbf{H}_k$ is the approximate Hessian matrix obtained by performing a second-order Taylor expansion of the merit function at current point ${u}^{(k)}$ and taking the value. While $\mathbf{b}_{lb}$ and $\mathbf{b}_{ub}$ respectively represent the lower and upper limit values of the variable. In this study, for transmittance, it's $[0, 1]$ for transmittance and $[-2\pi, 2\pi]$ for phase. 

Next, the algorithm aims to find a search direction $\mathbf{d}_k$ in the iteration cycle $k$. Once QP sub-problem is solved, $\mathbf{d}_k$ could be obtained, the optimization variables are updated according to:

\begin{equation}
	\mathbf{u}^{(k+1)} = \mathbf{u}^{(k)} + \alpha^{(k)} \mathbf{d}_k
	\label{eq:variable_update}
\end{equation}
where $\alpha^{(k)} \in (0, 1]$ is the step length that get from the linear search. Once a reasonable value is formed, it could ensure the merit function converging towards the global minimum. 

 To optimize both the amplitude $\mathcal{A}(u,v)$ and phase $\phi(u,v)$ in the pupil plane, the merit function $J$ is defined as:

\begin{equation}
    J = \frac{\sum_{i,j \in \text{Dark}} I(i,j)}{\sum_{i,j \in \text{Core}} I(i,j)} \cdot \sqrt{ \frac{\sum_{i=1}^{N-1} (T_{i+1} - T_{i})^2}{N} }
	\label{eq:cost_function}
\end{equation}
where $I$ is the intensity of PSF at the focal plane, $\text{Dark}$ denotes the intensity per pixel within the dark zone, and $\text{Core}$ represents intensity per pixel within the energy-concentrated area.
The smoothness of different steps in filter is quantified using the Root Mean Square Gradient (Rdq) of the transmittance map, where $T_i$ is the transmittance of each ring. 
A lower value for this term corresponds to gentler transitions between adjacent rings, thus constraining the steepness and improving the filter's manufacturability. 
The merit function is therefore designed to simultaneously minimize the normalized intensity in the dark hole and promote filter smoothness.
A high Rdq value indicates that there are steeper slopes or sharp height changes on the surface, while the low Rdq value indicates the gentle surface and the changes are smoother. 

\begin{figure}[!htb]
	\centering
	\begin{subfigure}[b]{0.5\columnwidth}
		\centering
		\includegraphics[width=0.8\textwidth]{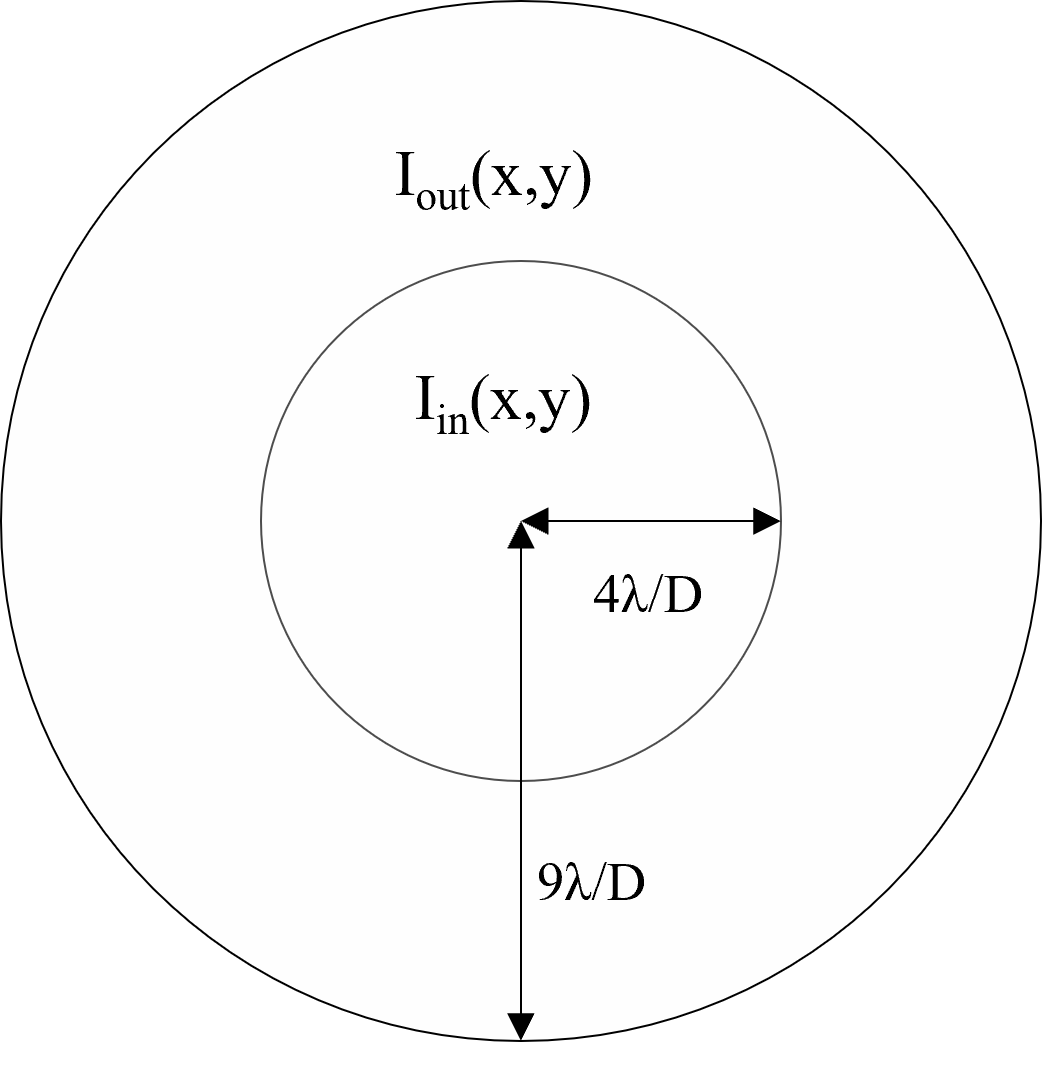}
		\caption{} 
		\label{fig:fig1a}
	\end{subfigure}
	\begin{subfigure}[b]{0.32\columnwidth}
		\centering
		\includegraphics[width=0.8\textwidth]{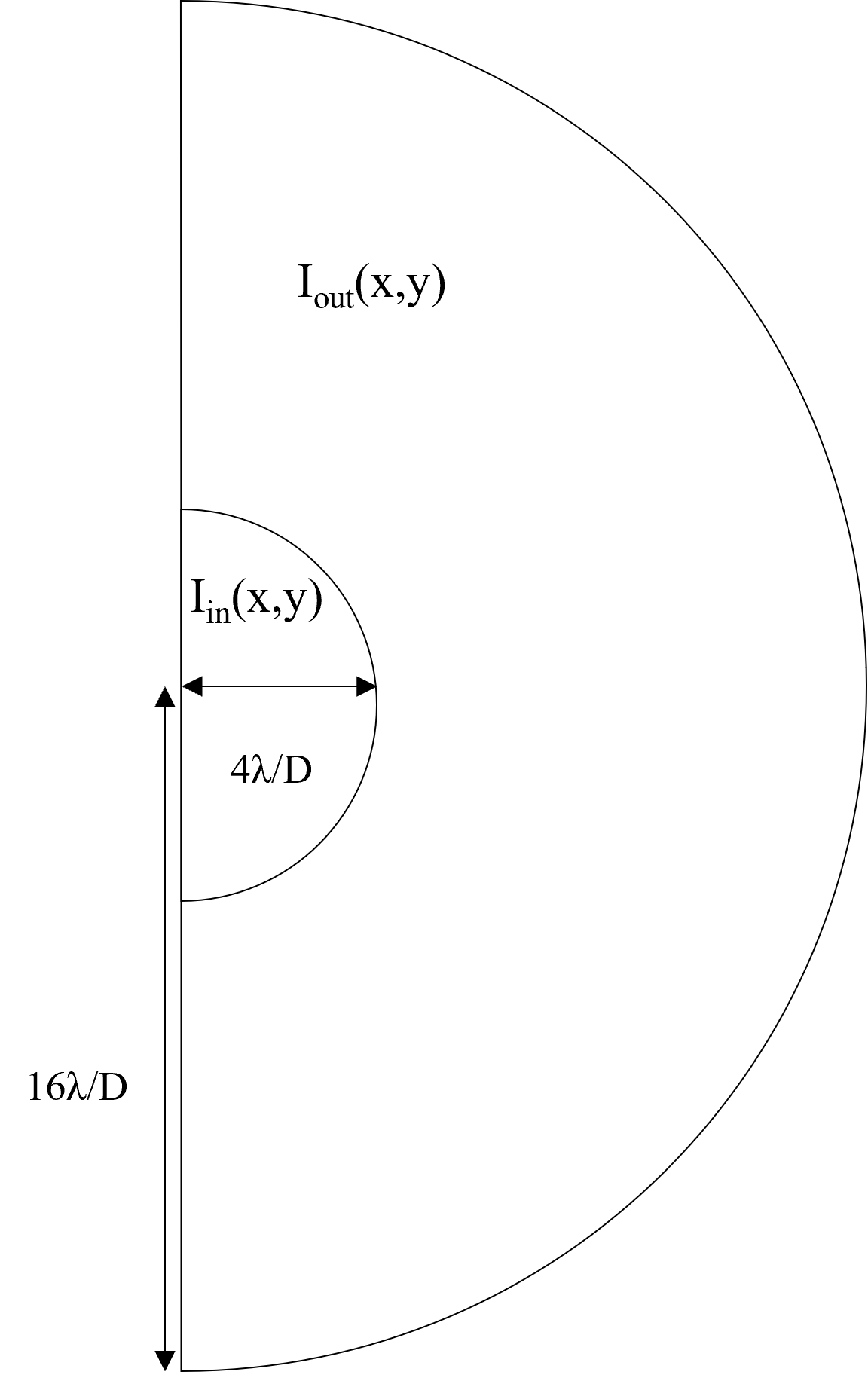}
		\caption{} 
		\label{fig:fig1b}
	\end{subfigure}
	\caption{Schematic diagram of the high-contrast imaging regions. (a) The full $360^{\circ}$ annular region. (b) The $180^{\circ}$ D-shaped region.}
	\label{fig:region_geometry}
\end{figure}

As the result, we use Rdq factor to ensure to constrain the sharp changes of the transmittance transitions between neighboring steps. 
This evaluation function aims to minimize Rdq and the value obtained by dividing the energy of the dark zone by the energy contained within the energy-concentrated area. 
The range of the high-contrast imaging region in this paper is shown in Fig.~\ref{fig:region_geometry}, with optimization performed for both the full field and half-circular regions.

\begin{figure}[!htb]
	\centering
	\includegraphics[width=0.9\columnwidth]{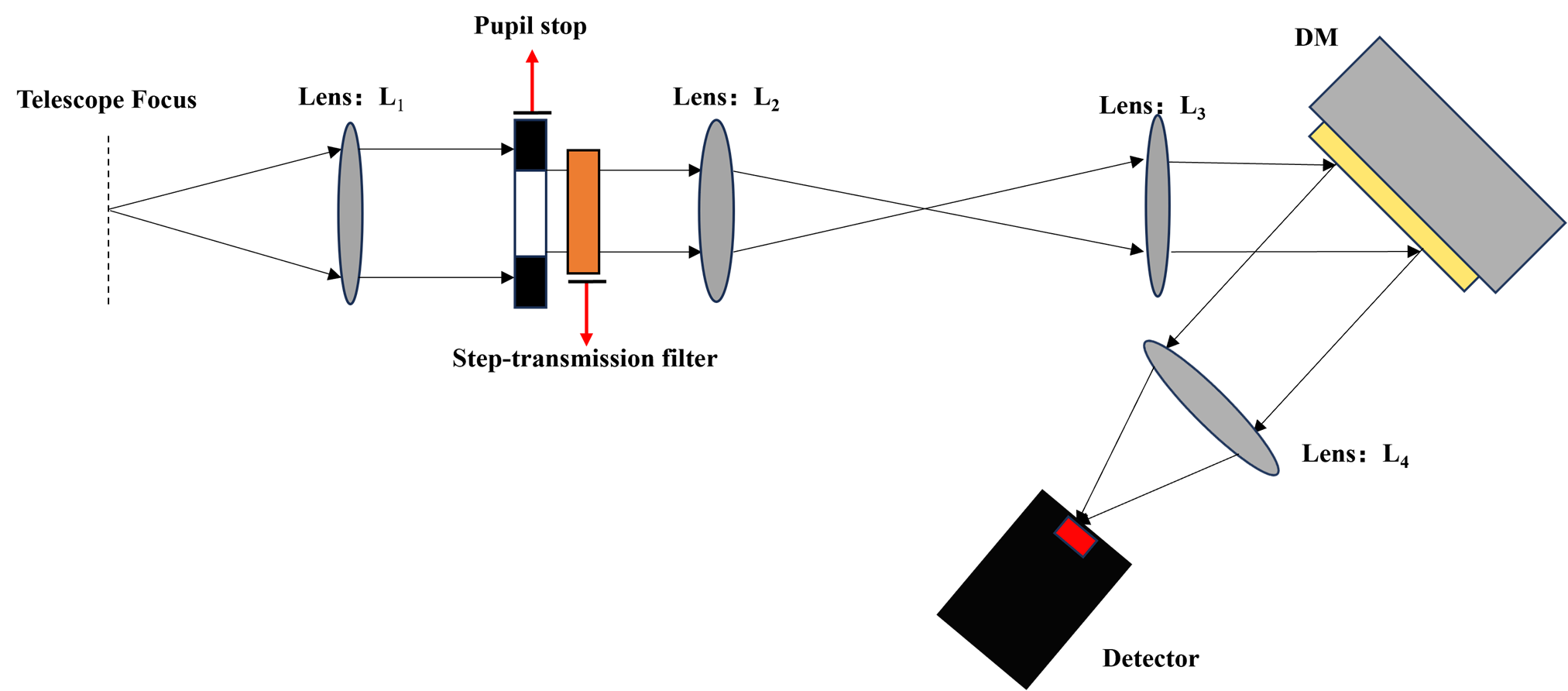}
	\caption{Schematic diagram of the coronagraph with a circular step-transmission apodization scheme.}
	\label{fig:coronagraph_setup}
\end{figure}

In the focal plane, the region within an angular distance of $0-4\,\lambda/D$ from the PSF center is defined as the energy-concentrated region. Two target dark zones are designated: a 360° full circular shaped region with an angular separation of $4-9\,\lambda/D$, and a $180^{\circ}$ shaped region from $4-16\,\lambda/D$. It corresponds to an IWA of $4\,\lambda/D$, OWA of $9\,\lambda/D$ and $16\,\lambda/D$ for two kinds, varying according to the optimized area.
Fig.~\ref{fig:coronagraph_setup} shows the structure of the coronagraph. Stellar light first converges at the telescope focus, then is converted into a parallel beam by collimating lens L1. This parallel beam passes through a pupil stop, follow by a step-transmission apodization scheme to adjust the light intensity distribution. The beam then passes through imaging lens L2 and collimating lens L3, converging to the pupil plane where a DM performs phase correction. Finally, the beam is refocused by imaging lens L4 and detected by a detector, forming a high-contrast imaging region on the imaging focal plane.

\section{OPTIMIZATION FOR AMPLITUDE APODIZATION AND WAVEFRONT CORRECTION}
\label{sect:optimization}
\subsection{Monochromatic Simulation}
\label{sec:Monochromatic Simulation}%

\begin{figure}[!htb]
	\centering
	\begin{minipage}[b]{0.33\columnwidth}
		\centering
		\includegraphics[width=\textwidth]{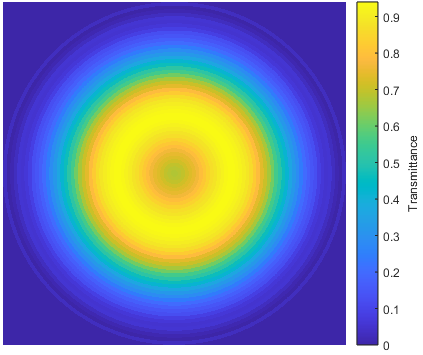}
		\vspace{2mm}
		\textbf{(a)}
		\label{fig:fig3a}
	\end{minipage}
	\quad
	\begin{minipage}[b]{0.4\columnwidth}
		\centering
		\includegraphics[width=\textwidth]{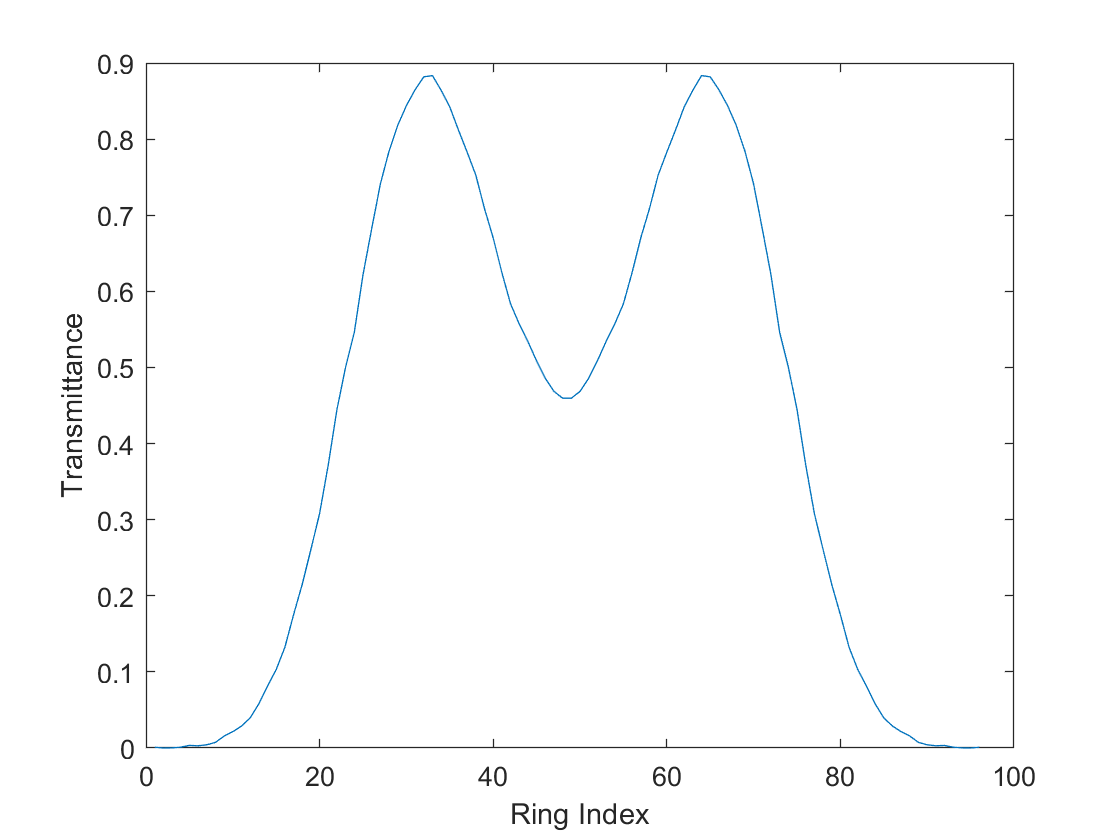}
		\vspace{2mm}
		\textbf{(b)}
		\label{fig:fig3b}
	\end{minipage}
	
	\vspace{2mm} %
	\begin{minipage}[b]{0.38\columnwidth}
		\centering
		\includegraphics[width=\textwidth]{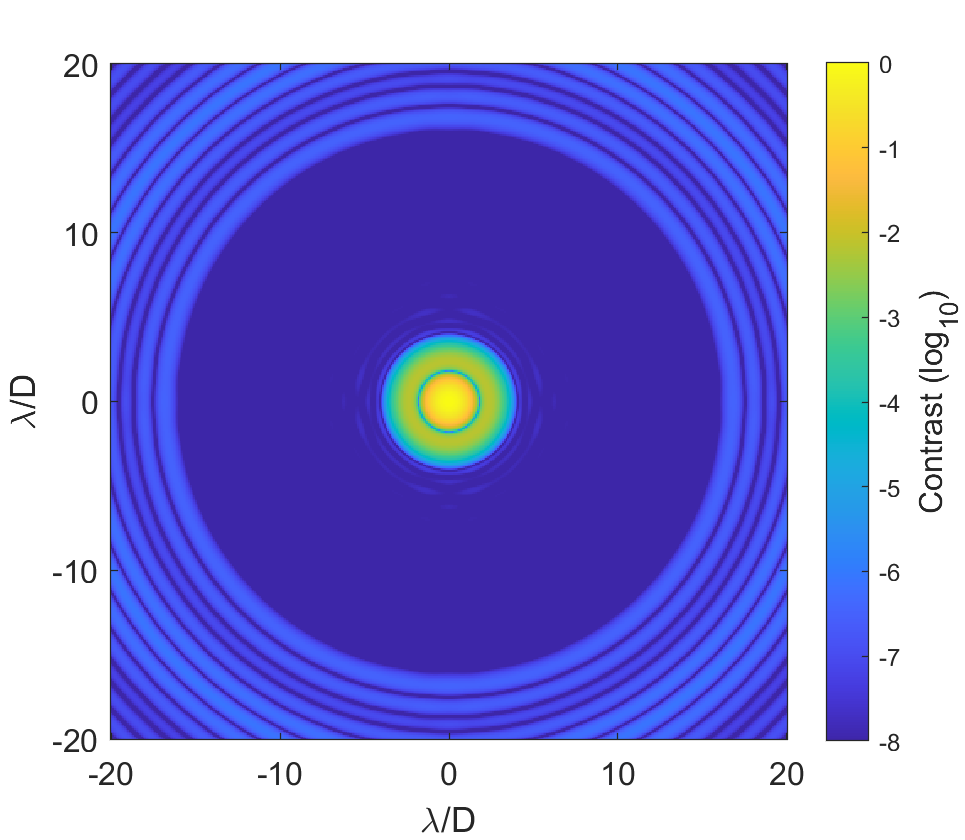}
		\vspace{2mm}
		\textbf{(c)}
		\label{fig:fig3c}
	\end{minipage}
	\quad
	\begin{minipage}[b]{0.45\columnwidth}
		\centering
		\includegraphics[width=\textwidth]{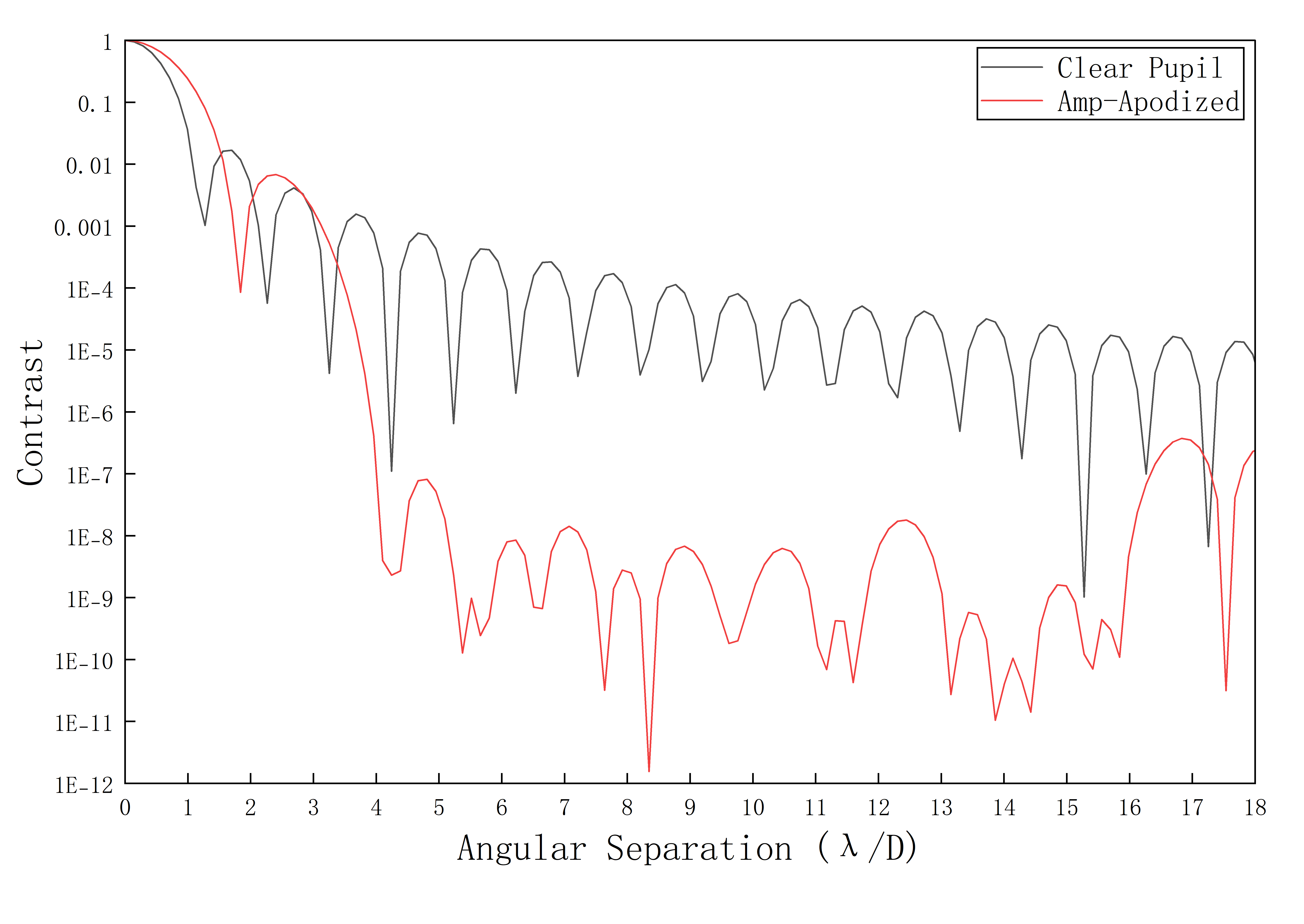}
		\vspace{2mm}
		\textbf{(d)}
		\label{fig:fig3d}
	\end{minipage}
	\caption{Results of pupil apodization optimization. (a) The amplitude distribution diagram of the step-transmission apodization scheme. (b) The transmittance curve along the diameter direction. (c) The PSF image on the focal plane modulated by the step-transmission apodization scheme. (d) Contrast curve of the PSF in a complete circular $4-16\,\lambda/D$ optimization range, the black line represent clear pupil while the red line refer to pupil apodization optimization. }
	\label{fig:monochromatic_results}
\end{figure}

In this section, we present the simulation results using a monochromatic light source. The SQP algorithm is employed to design the step-transmission apodization scheme, where the transmittance of each ring is treated as an independent variable for simultaneous iterative optimization. After a number of iterations, the algorithm converges, ultimately achieving an average contrast of $1.09 \times 10^{-8}$ within the target dark hole. The result of amplitude distribution and the optimized filter's ring-by-ring transmittance are shown in Fig.~\ref{fig:monochromatic_results}. The smoothness parameter, Rdq, is reduced to 0.0426, a significant improvement compared to the value of 2.0205 in our team's previous work (\citealt{Shen...2020}). The final PSF obtained after amplitude apodization is also presented.
\begin{figure}[!htb]
	\centering
	
	\begin{minipage}[b]{0.35\columnwidth}
		\centering
		\includegraphics[width=\textwidth]{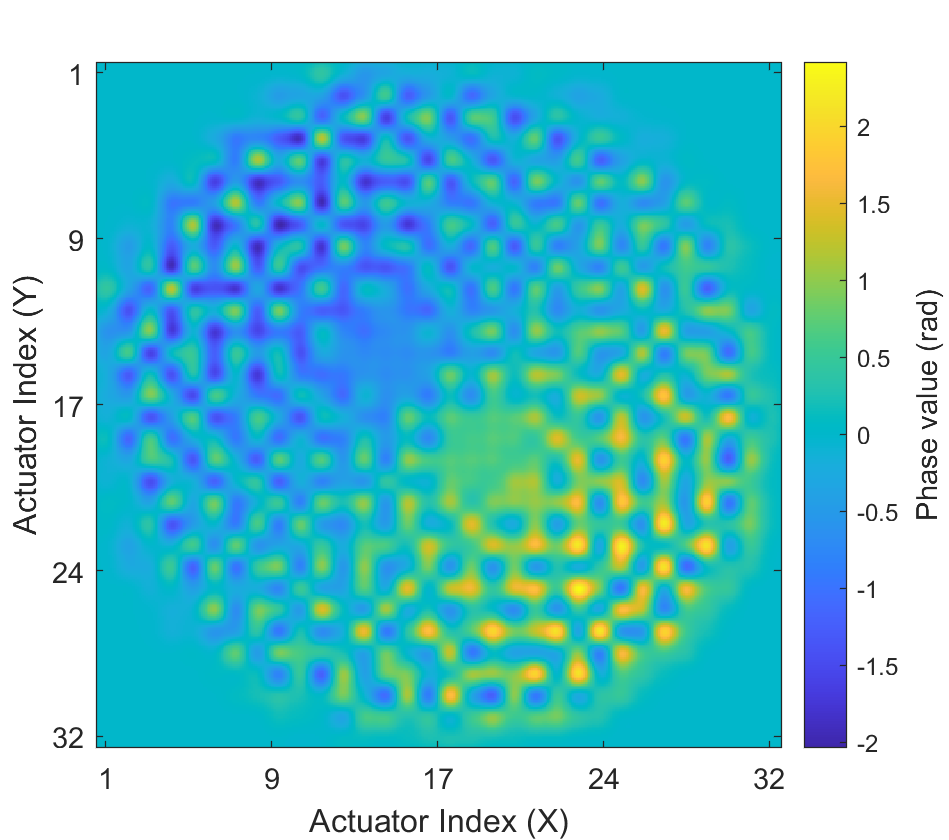}
		\vspace{2mm}
		\textbf{(a)}
	\end{minipage}
	\quad
	\begin{minipage}[b]{0.35\columnwidth}
		\centering
		\includegraphics[width=\textwidth]{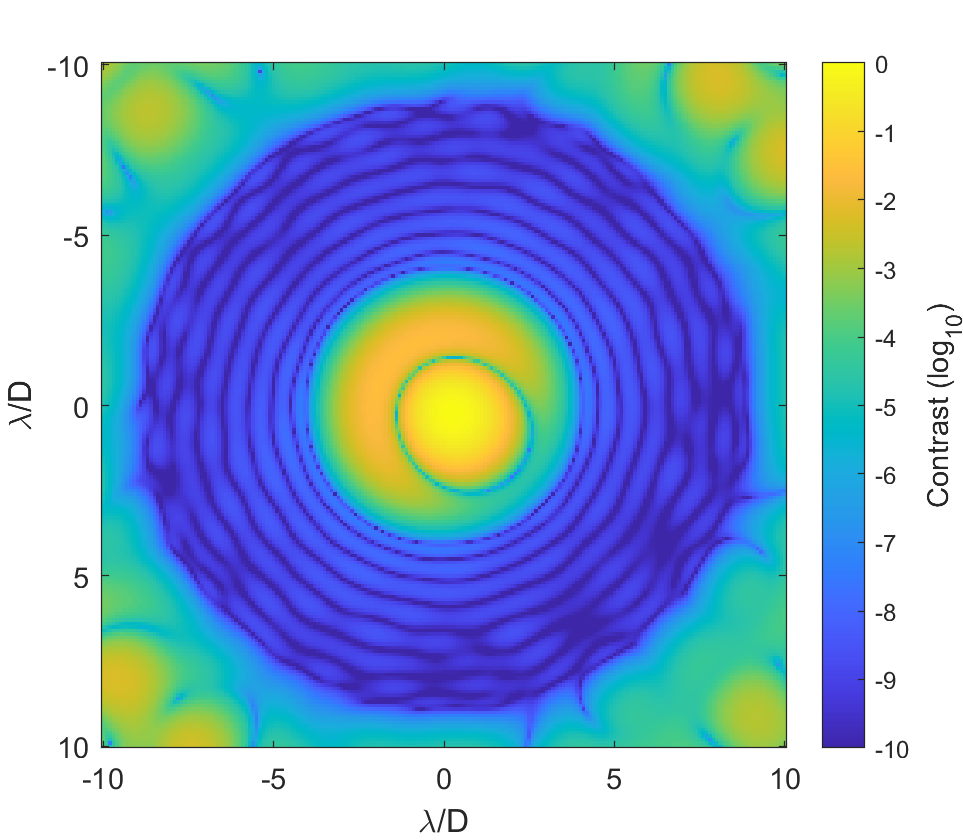}
		\vspace{2mm}
		\textbf{(b)}
	\end{minipage}
	
	\vspace{2mm} 
	\begin{minipage}[b]{0.35\columnwidth}
		\centering
		\includegraphics[width=\textwidth]{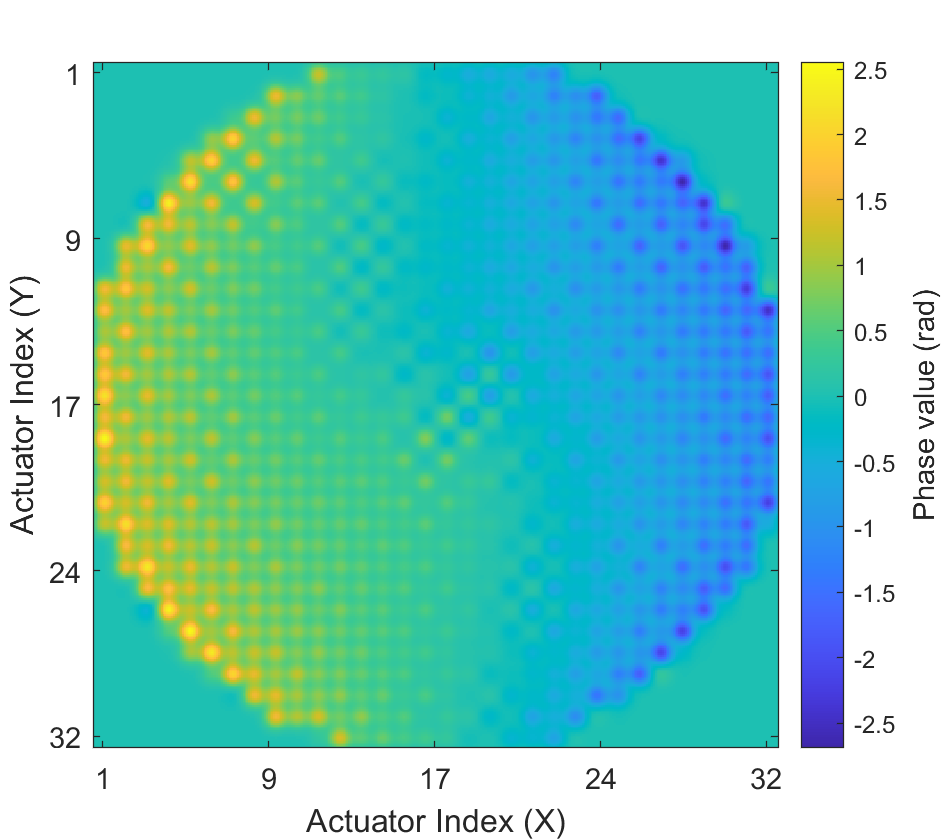}
		\vspace{2mm}
		\textbf{(c)}
	\end{minipage}
	\quad
	\begin{minipage}[b]{0.35\columnwidth}
		\centering
		\includegraphics[width=\textwidth]{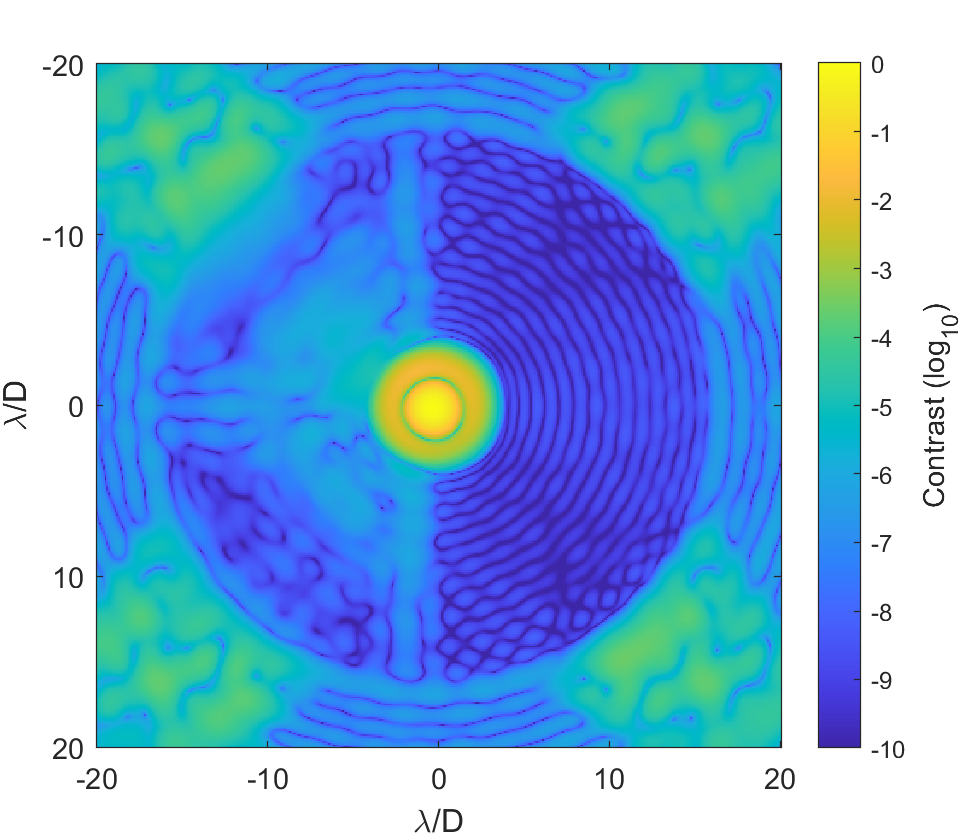}
		\vspace{2mm}
		\textbf{(d)}
	\end{minipage}
	
	\caption{Monochromatic results. (a) DM phase distribution map, (b) and the corresponding PSF image on the focal plane in the $4-9\,\lambda/D$ optimization range.  (c) DM phase distribution map, (d) and the corresponding PSF image on the focal plane in the half of $4-16\,\lambda/D$ optimization range.}
	\label{fig:dm_and_psf_results}
\end{figure}
\begin{figure}[!htb]
	\centering
	\begin{minipage}[b]{0.48\columnwidth}
		\centering
		\includegraphics[width=\textwidth]{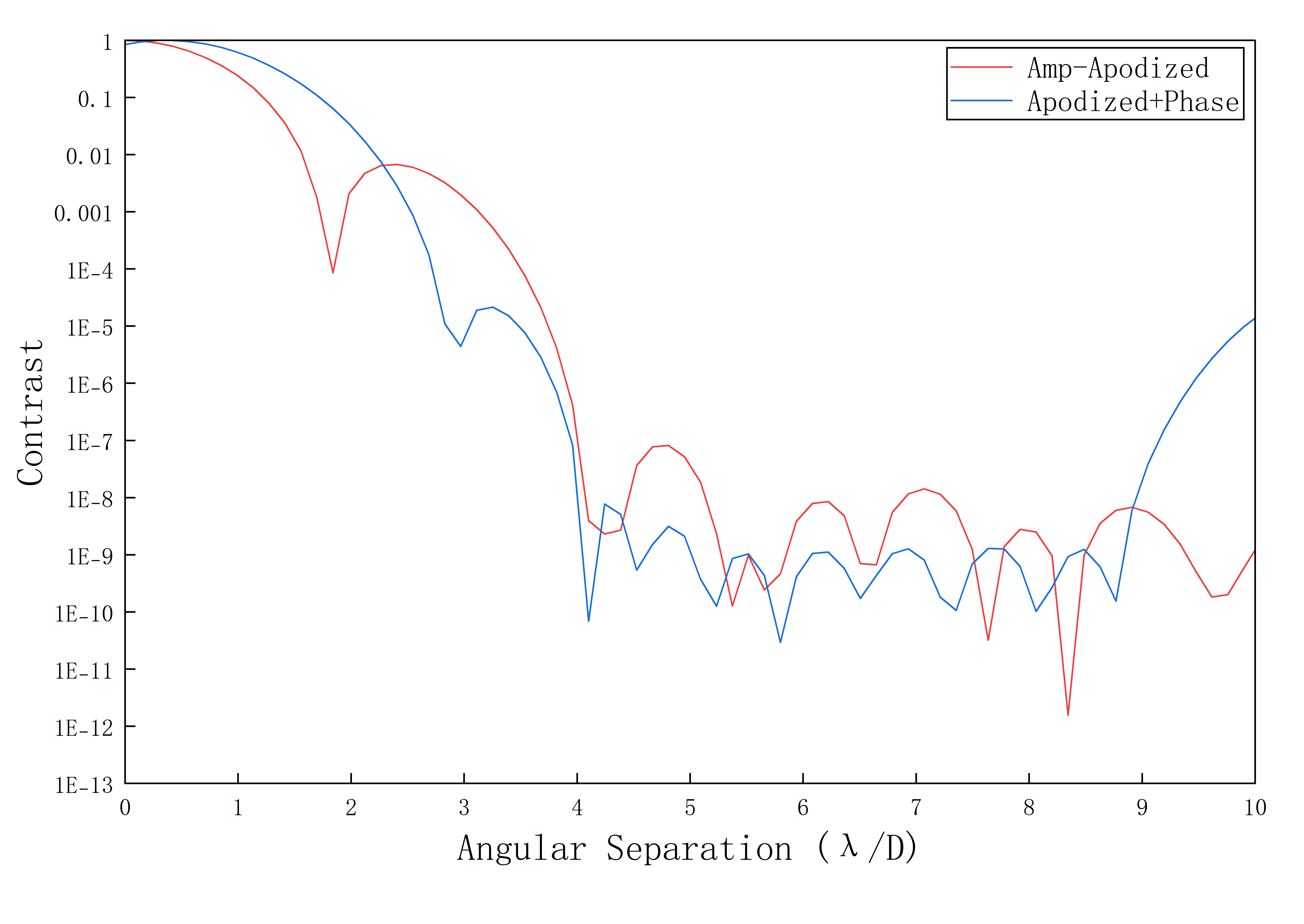}
		\vspace{5mm} 
		\textbf{(a)} 
	\end{minipage}
	\quad
	\begin{minipage}[b]{0.48\columnwidth}
		\centering
		\includegraphics[width=\textwidth]{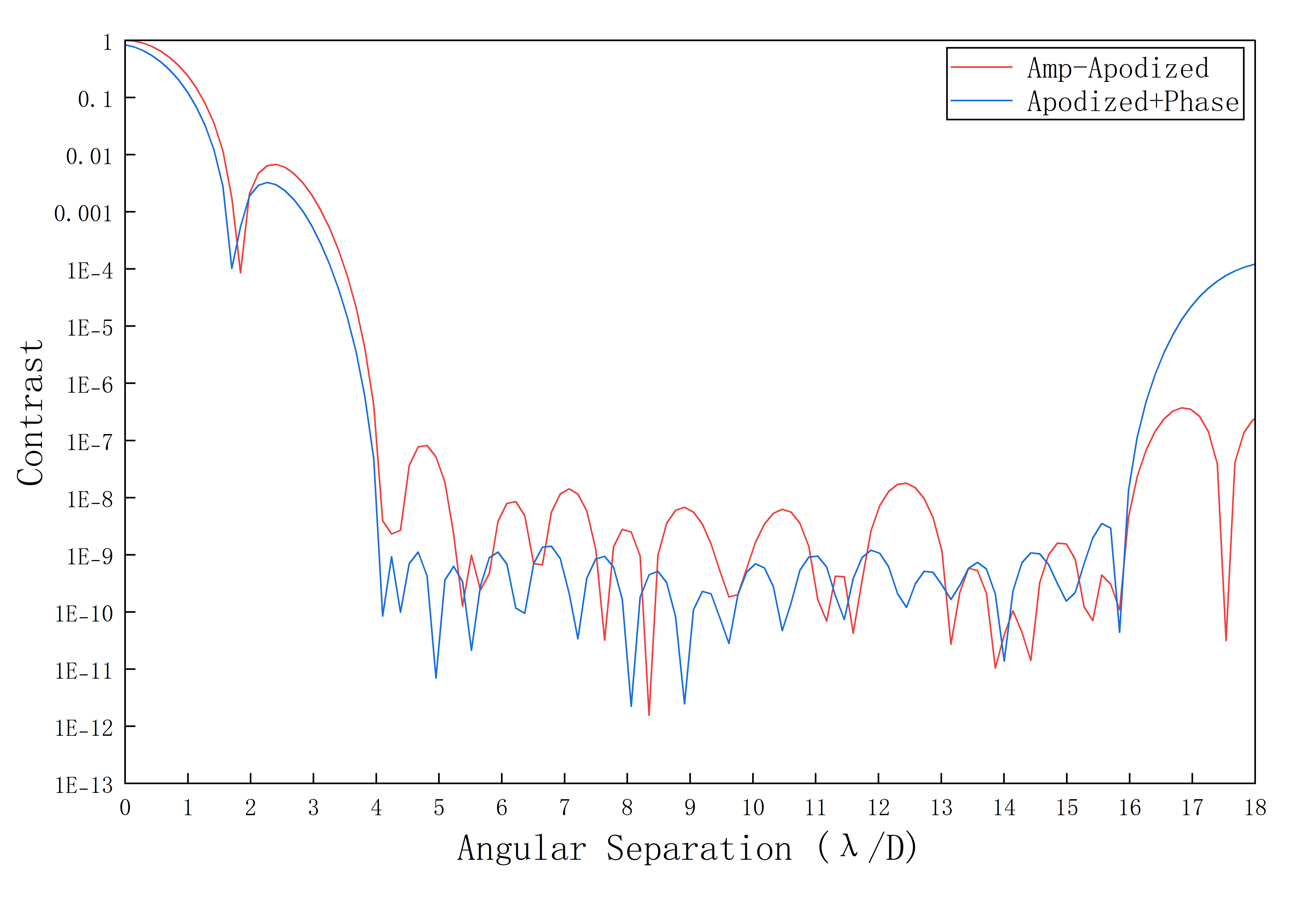}
		\vspace{5mm} 
		\textbf{(b)} 
	\end{minipage}
	
	\caption{Contrast curve of the PSF. (a) In the $4-9\,\lambda/D$ optimization range. (b) In the $4-16\,\lambda/D$ optimization range. The red lines are the results from Section 3.1 and the blue lines are the results after phase correction of $5\%$ bandwidth.}
	\label{fig:contrast_curves}
\end{figure}

The effective control range of the wavefront correction system is constrained by the Nyquist sampling theorem. For a DM with $N \times N$ units, the theoretical upper limit of the correction region is $N/2 \times \lambda/D$. The imaging contrast of the system follows the empirical model
\begin{equation}
    C = \pi \left( \frac{2\pi \sigma}{N\lambda} \right)^2
\end{equation}
where $\sigma$ is the root mean square (RMS) error of the mirror surface shape, and $N$ is the number of DM units. The model indicates that increasing the number of DM units or reducing the correction region both contribute to improving imaging contrast. In the simulation experiment, a $32 \times 32$ units DM is used, with a maximum theoretical correction aperture of $16\,\lambda/D$. The phase values of the $32 \times 32$ DM units are first arranged into a matrix, then mapped onto the corresponding unit-center positions on the high-resolution pupil grid, and finally converted into a continuous phase distribution over the pupil by convolution with the influence function of DM. In this work, the influence function is modeled by a Gaussian function, and its width is set to $\sigma_{\mathrm{if}} = 0.35\,p_{\mathrm{unit}}$, where $p_{\mathrm{unit}}$ denotes the spacing of adjacent DM units on the pupil grid. This setting allows the phase response of each DM unit to extend smoothly to neighboring regions, thereby providing a continuous approximation of the DM surface over the pupil. To improve local contrast, part of this theoretical range is selected as the wavefront correction region. Each mirror unit is treated as an independent control variable; after multiple rounds of iterative optimization, an average contrast of $1.24 \times 10^{-9}$ is achieved across the full $4-9\,\lambda/D$ region, with a system transmittance of $27.11\%$. Fig.~\ref{fig:dm_and_psf_results} shows the phase distribution map of the optimized DM and the corresponding focal-plane PSF. Comparing the contrast curves under three scenarios: unmodulated (black line), amplitude modulation only (blue line), and combined phase correction (red line), as is shown in Fig.~\ref{fig:contrast_curves}, the results demonstrate that phase correction significantly improves contrast in the target region.

Iterative wavefront correction is also performed for the half-circular region in the focal plane ranging $4-16\,\lambda/D$. Ultimately, an average contrast of $6.97 \times 10^{-10}$ is achieved in this region, with the same system transmittance. 
Fig.~\ref{fig:dm_and_psf_results} also shows the phase distribution generated by the optimized DM and the corresponding focal-plane PSF and Fig.~\ref{fig:contrast_curves} compares the contrast curves in this optimization region, where the red line represents the final performance after introducing wavefront correction. The result maintains an average contrast on the order of $10^{-9}$ under monochromatic condition.

\subsection{Optimization for 5 percent Bandwidth in the Visible Wavelength Range}
\label{sec:Optimization for 5 percent Bandwidth in the Visible Wavelength Range}%

While the monochromatic simulation demonstrates the theoretical performance of the coronagraph, astronomical telescopes observe certain bands of light during their detection missions. 
Phase modulation has different effects on light of different wavelengths, therefore, extending the simulation to a finite bandwidth is essential to verify the system's practicality. 
In this subsection, to simulate the impact of visible bandwidth on imaging during actual detection, the incident light is selected to cover a 5\% bandwidth centered at 661 nm (ranging from 645 nm to 677 nm). 
For computational efficiency and to reduce iteration time in practical applications, five wavelengths are selected, the PSF calculation results are summed and normalized.

\begin{figure}[!htb]
	\centering
	
	\begin{minipage}[b]{0.35\columnwidth}
		\centering
		\includegraphics[width=\textwidth]{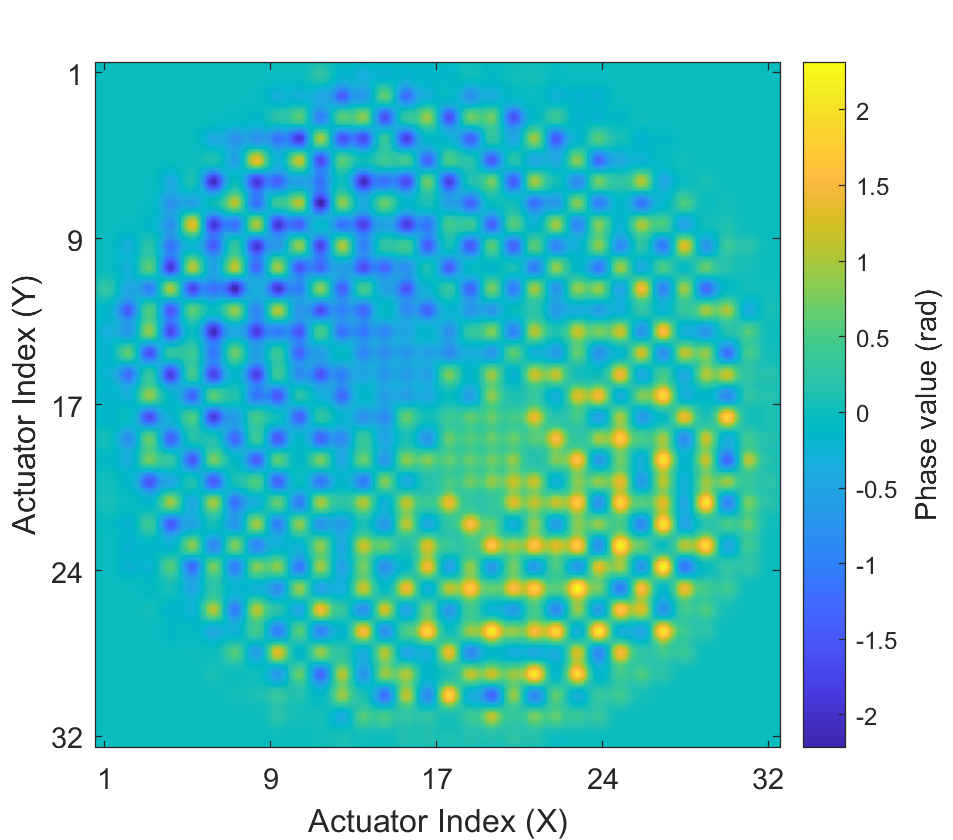}
		\vspace{2mm}
		\textbf{(a)}
	\end{minipage}
	\quad
	\begin{minipage}[b]{0.35\columnwidth}
		\centering
		\includegraphics[width=\textwidth]{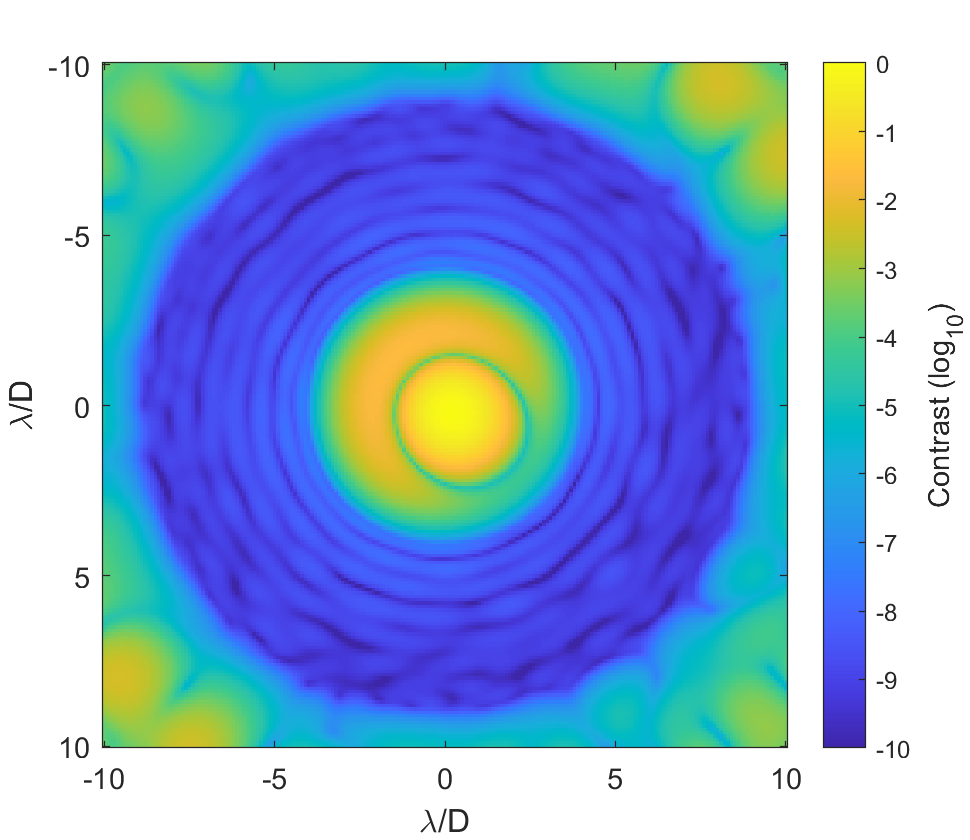}
		\vspace{2mm}
		\textbf{(b)}
	\end{minipage}
	
	\vspace{2mm} 
	\begin{minipage}[b]{0.35\columnwidth}
		\centering
		\includegraphics[width=\textwidth]{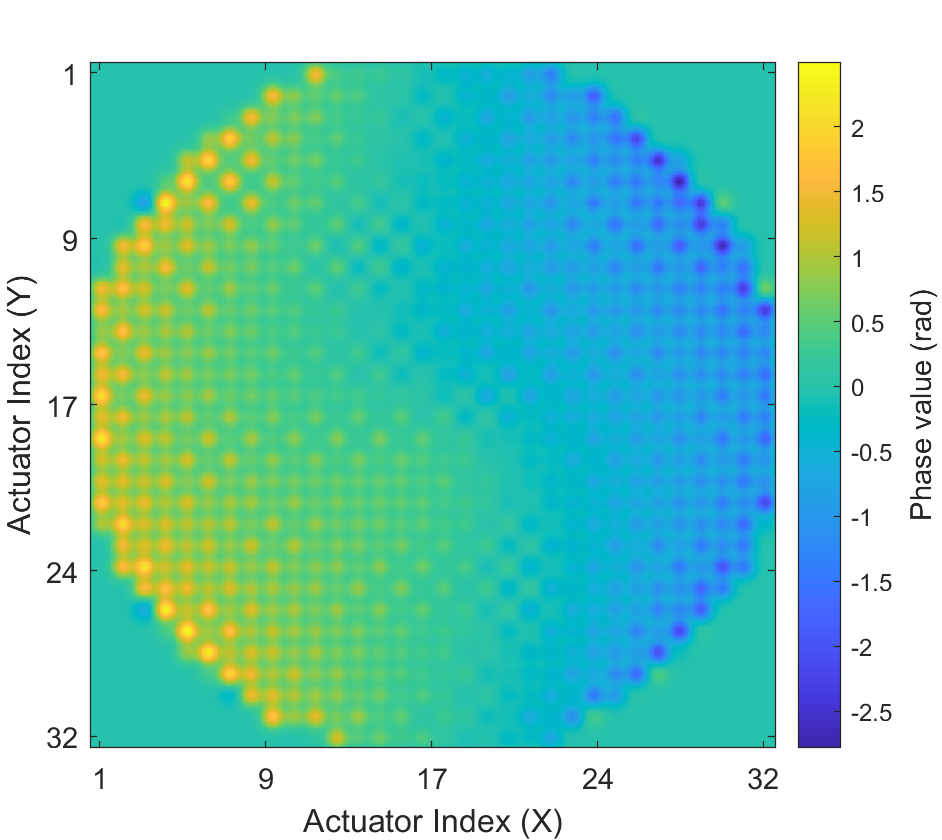}
		\vspace{2mm}
		\textbf{(c)}
	\end{minipage}
	\quad
	\begin{minipage}[b]{0.35\columnwidth}
		\centering
		\includegraphics[width=\textwidth]{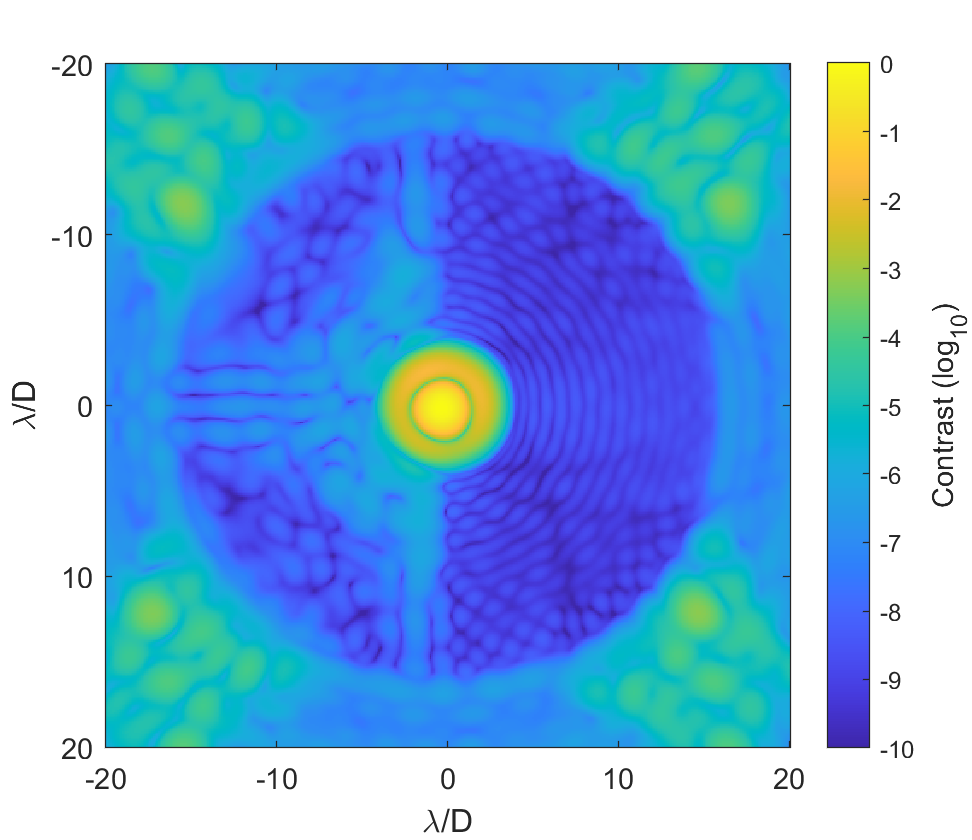}
		\vspace{2mm}
		\textbf{(d)}
	\end{minipage}
	
	\caption{5\% bandwidth in the visible wavelength range. (a) DM phase distribution diagram, (b) and the corresponding PSF image on the focal plane in the $4-9\,\lambda/D$ optimization range.  (c) DM phase distribution diagram, (d) and the corresponding PSF image on the focal plane in the half of $4-16\,\lambda/D$ optimization range.}
	\label{fig:visible_wavelength_psf_results}
\end{figure}
\begin{figure}[!htb]
	\centering
	\begin{minipage}[b]{0.48\columnwidth}
		\centering
		\includegraphics[width=\textwidth]{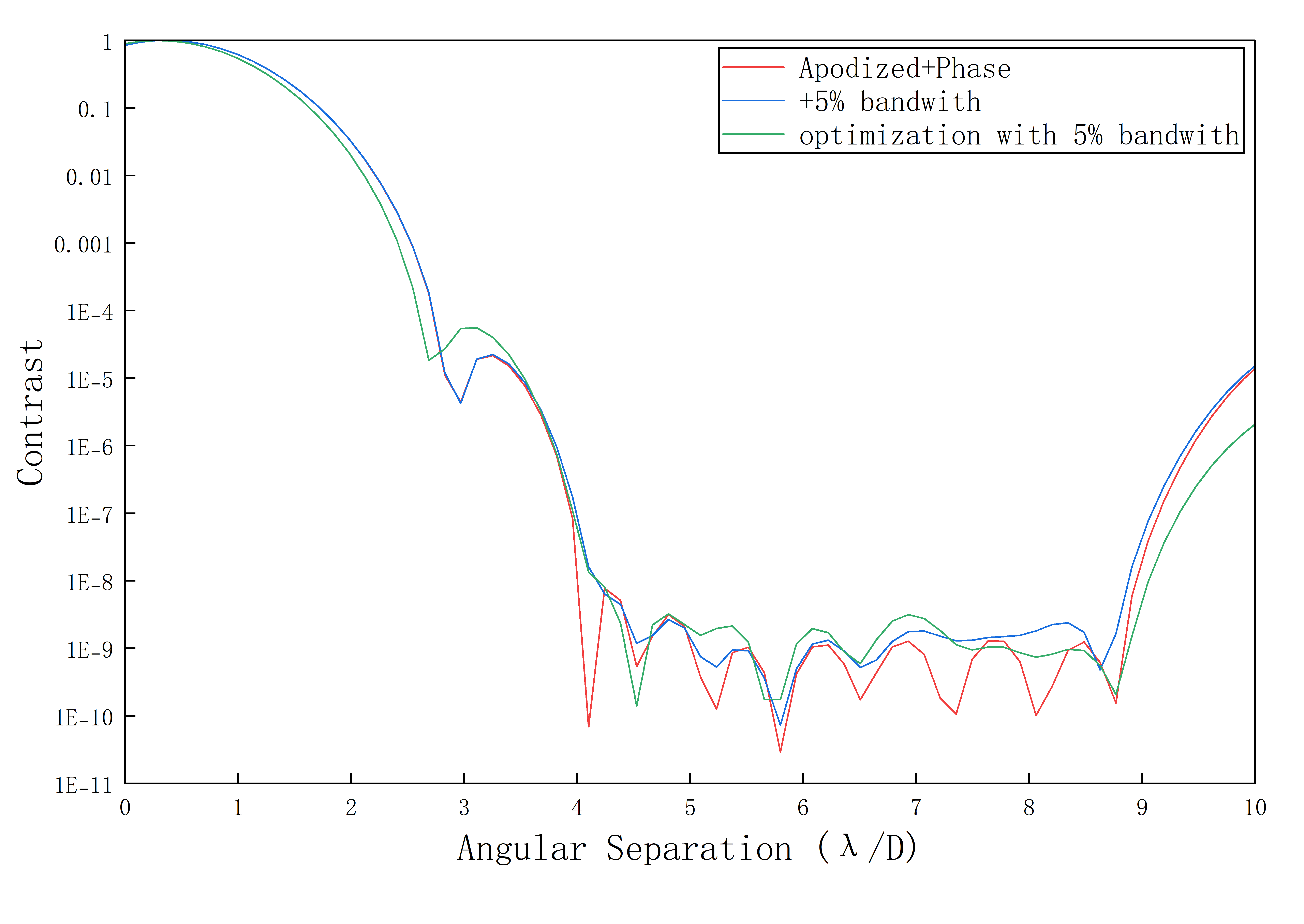}
		\vspace{2mm} 
		\textbf{(a)} 
	\end{minipage}
	\quad
	\begin{minipage}[b]{0.48\columnwidth}
		\centering
		\includegraphics[width=\textwidth]{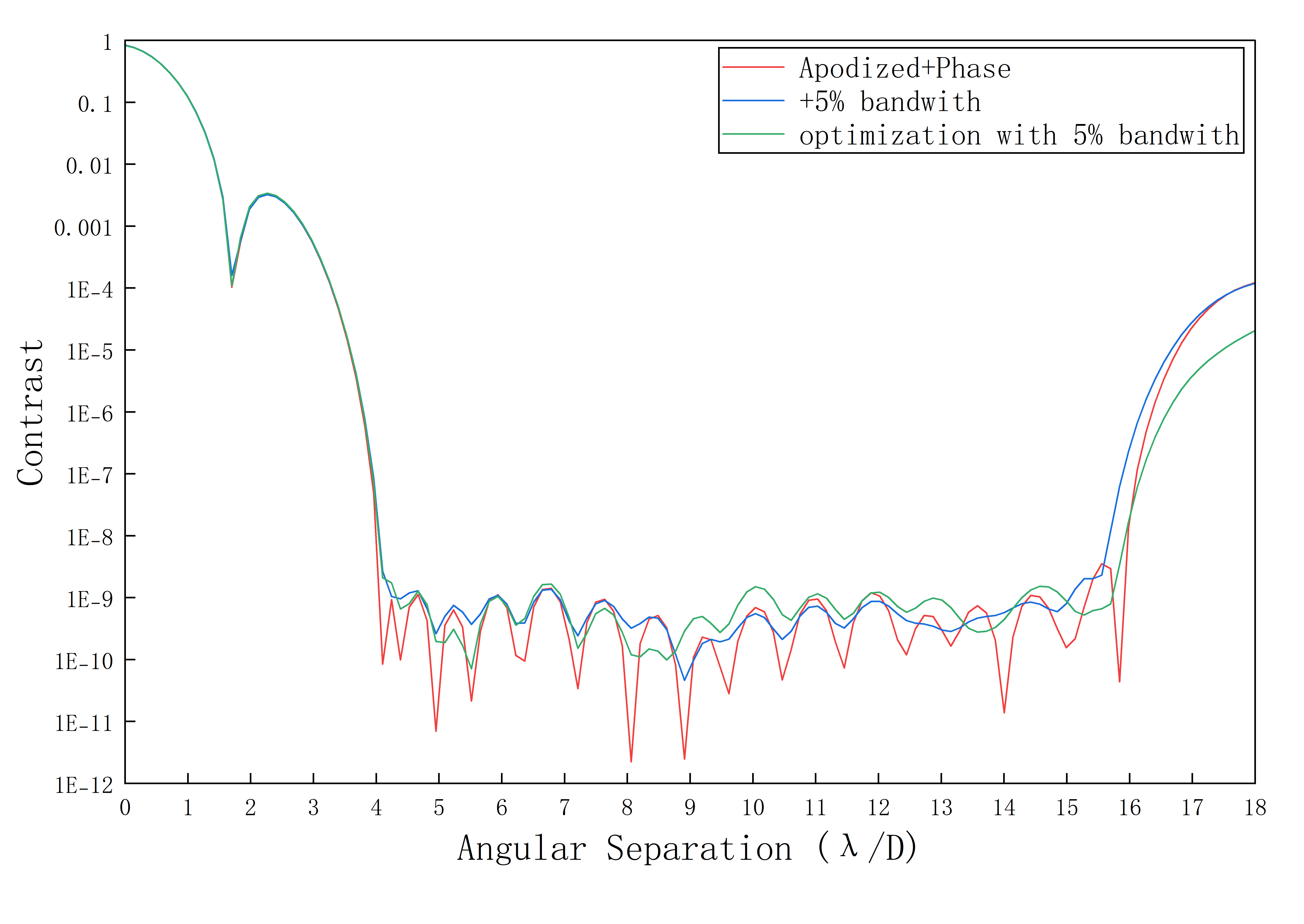}
		\vspace{2mm} 
		\textbf{(b)} 
	\end{minipage}
	
	\caption{Contrast curve of the PSF. (a) In the $4-9\,\lambda/D$ optimization range. (b) In the $4-16\,\lambda/D$ optimization range. Red lines are the results from Section 3.1, blue lines are deteriorated outcomes caused by the impact of $5\%$ bandwidth and green lines are the optimized results after phase correction of $5\%$ bandwidth.}
	\label{fig:visible_contrast_curves}
\end{figure}

Optimization is performed for the full $4-9\,\lambda/D$ region and the half $4-16\,\lambda/D$ region, respectively, and the results are compared with the conclusions in Section 3.1. 
The DM phase distributions and corresponding PSF imaging results for the two optimization ranges are shown in Fig.~\ref{fig:visible_wavelength_psf_results}. Contrast curves in the optimization regions are shown in Fig.~\ref{fig:visible_contrast_curves}.

With the impact of 5\% bandwidth, the overall contrast have dropped. The average contrast are $2.37 \times 10^{-9}$ in the $4-9\,\lambda/D$ region and $4.22 \times 10^{-9}$ in the $4-16\,\lambda/D$ region. As shown in the blue lines in Fig.~\ref{fig:visible_contrast_curves}.
The results show that phase correction cannot achieve the best modulation performance for all wavelengths at the same time, leading to shifts in the frequency components of star light in the PSF across different wavelengths. 

The overall contrast after optimization is lower than that for monochromatic light: the average contrast ranges from $1.93 \times 10^{-9}$ in the $4-9\,\lambda/D$ region to $9.33 \times 10^{-10}$ in the $4-16\,\lambda/D$ region, maintaining a contrast on the order of $10^{-9}$  within the 5\% bandwidth.

\subsection{Optimization with System Wavefront Aberrations}
\label{sec:Optimization with System Wavefront Aberrations}%

\begin{figure}[!htb]
	\centering
	\includegraphics[width=0.4\columnwidth]{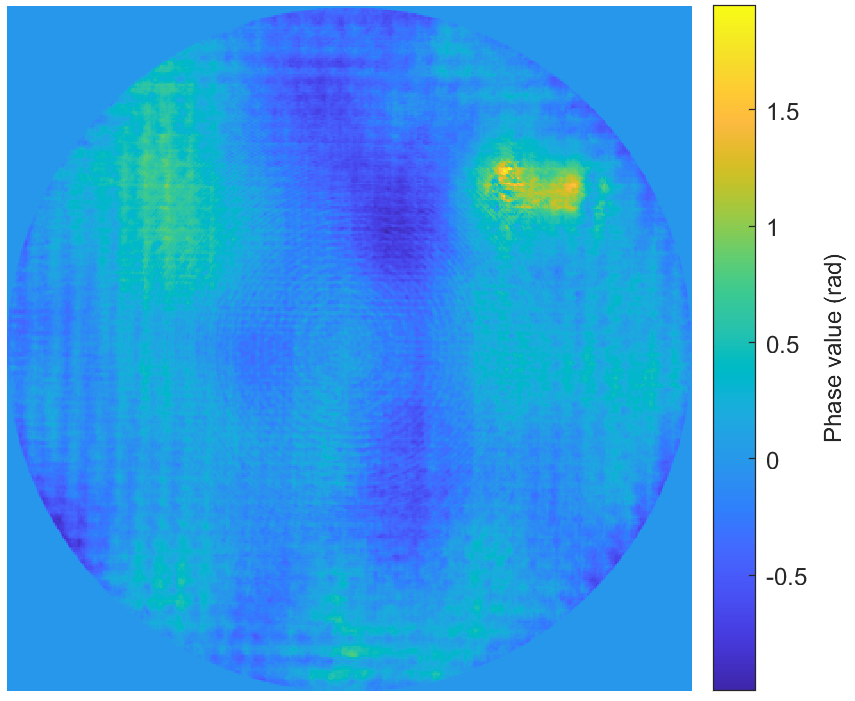}
	\caption{System wavefront aberration map with the reference wavelength 661 nm .}
	\label{fig:wavefront aberration}
\end{figure}

The present studies verify the feasibility of the proposed technical scheme in ideal optical system. However, coronagraph would inevitably suffer from wavefront aberrations introduced by manufacturing errors, for example, irregular surface of mirrors, equipment installation and adjustment error, these issues may cause the light from the host star to scatter to areas where we don't want it to go, which may result in a decrease in contrast. Uncorrected aberrations can cause the initial contrast in the optimized region to drop by three or four orders of magnitude even more, compared to the ideal case, which make it impossible to detect faint planetary signals. To evaluate the performance of the proposed scheme in such practical condition, we introduce measured wavefront aberration data from a Cool Planet Imaging Coronagraph (CPI-C) system to simulate optical imperfections and repeat the optimization process  (\citealt{WOS:001655222800001,WOS:001655234700001,2026ApJ...996L..31Z}). It is an instrument specifically designed for exoplanet imaging. As shown in Fig.~\ref{fig:wavefront aberration}, the error distribution across the pupil is not uniform, and there are obvious wavefront aberrations in part area at the edge of the image. In the simulation, this static wavefront aberration map is directly superposed on the ideal wavefront, serving as the initial state for DM phase correction. 

\begin{figure}[!htb]
	\centering
	
	\begin{minipage}[b]{0.35\columnwidth}
		\centering
		\includegraphics[width=\textwidth]{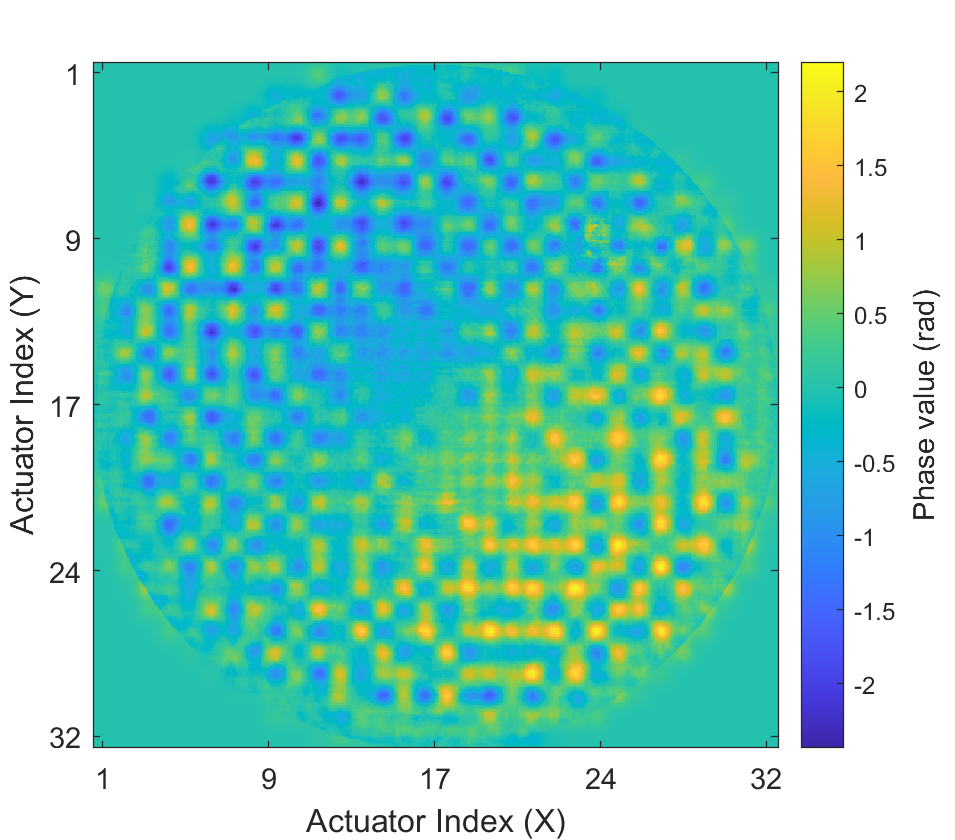}
		\vspace{2mm}
		\textbf{(a)}
	\end{minipage}
	\quad
	\begin{minipage}[b]{0.35\columnwidth}
		\centering
		\includegraphics[width=\textwidth]{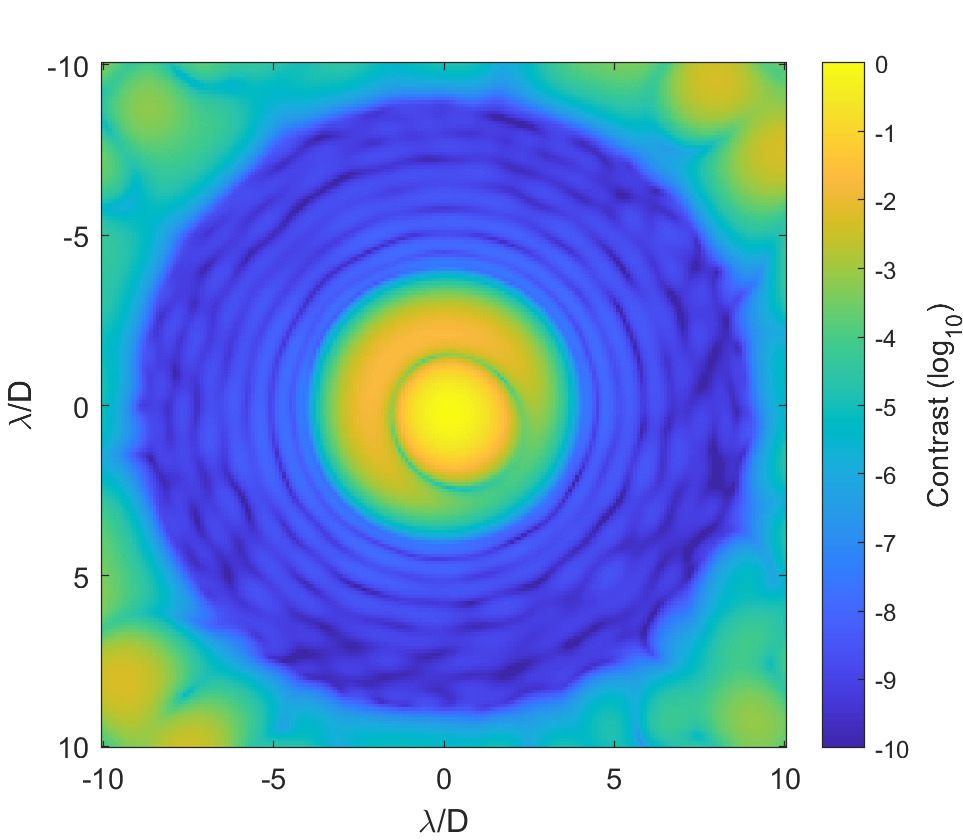}
		\vspace{2mm}
		\textbf{(b)}
	\end{minipage}
	
	\vspace{2mm} 
	\begin{minipage}[b]{0.35\columnwidth}
		\centering
		\includegraphics[width=\textwidth]{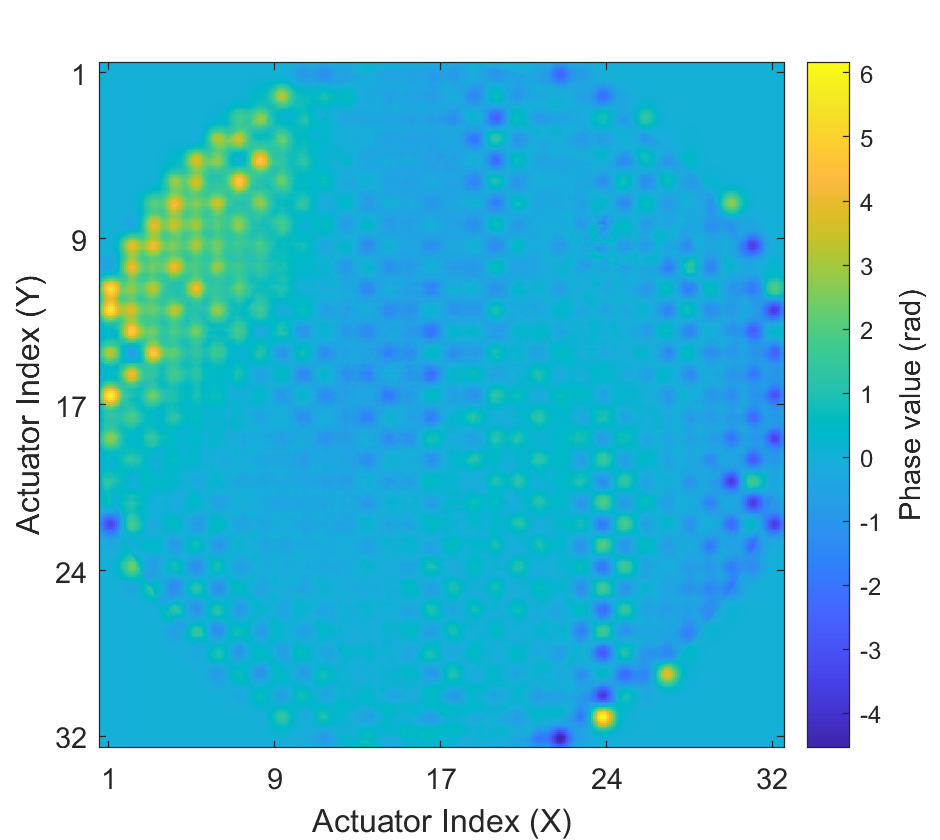}
		\vspace{2mm}
		\textbf{(c)}
	\end{minipage}
	\quad
	\begin{minipage}[b]{0.35\columnwidth}
		\centering
		\includegraphics[width=\textwidth]{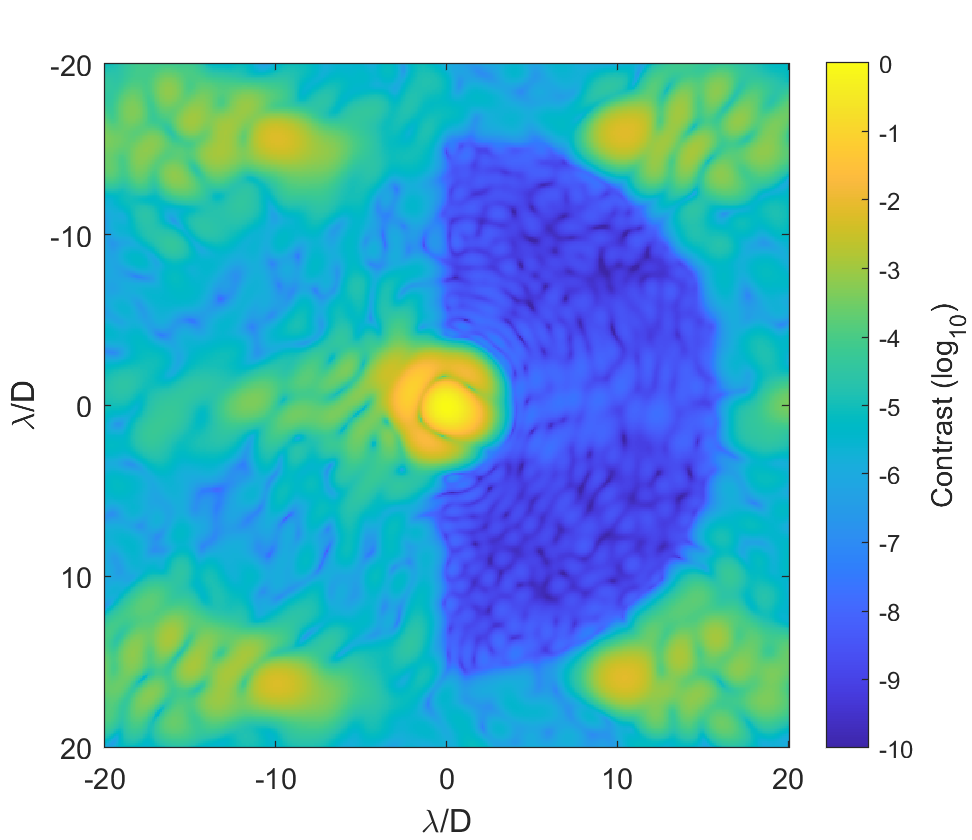}
		\vspace{2mm}
		\textbf{(d)}
	\end{minipage}
	
	\caption{5\% bandwidth with system wavefront aberration. (a) DM phase distribution map, (b) and the corresponding PSF image on the focal plane in the $4-9\,\lambda/D$ optimization range.  (c) DM phase distribution map, (d) and the corresponding PSF image on the focal plane in the half of $4-16\,\lambda/D$ optimization range.}
	\label{fig:wavefront_psf_results}
\end{figure}
\begin{figure}[!htb]
	\centering
	\begin{minipage}[b]{0.48\columnwidth}
		\centering
		\includegraphics[width=\textwidth]{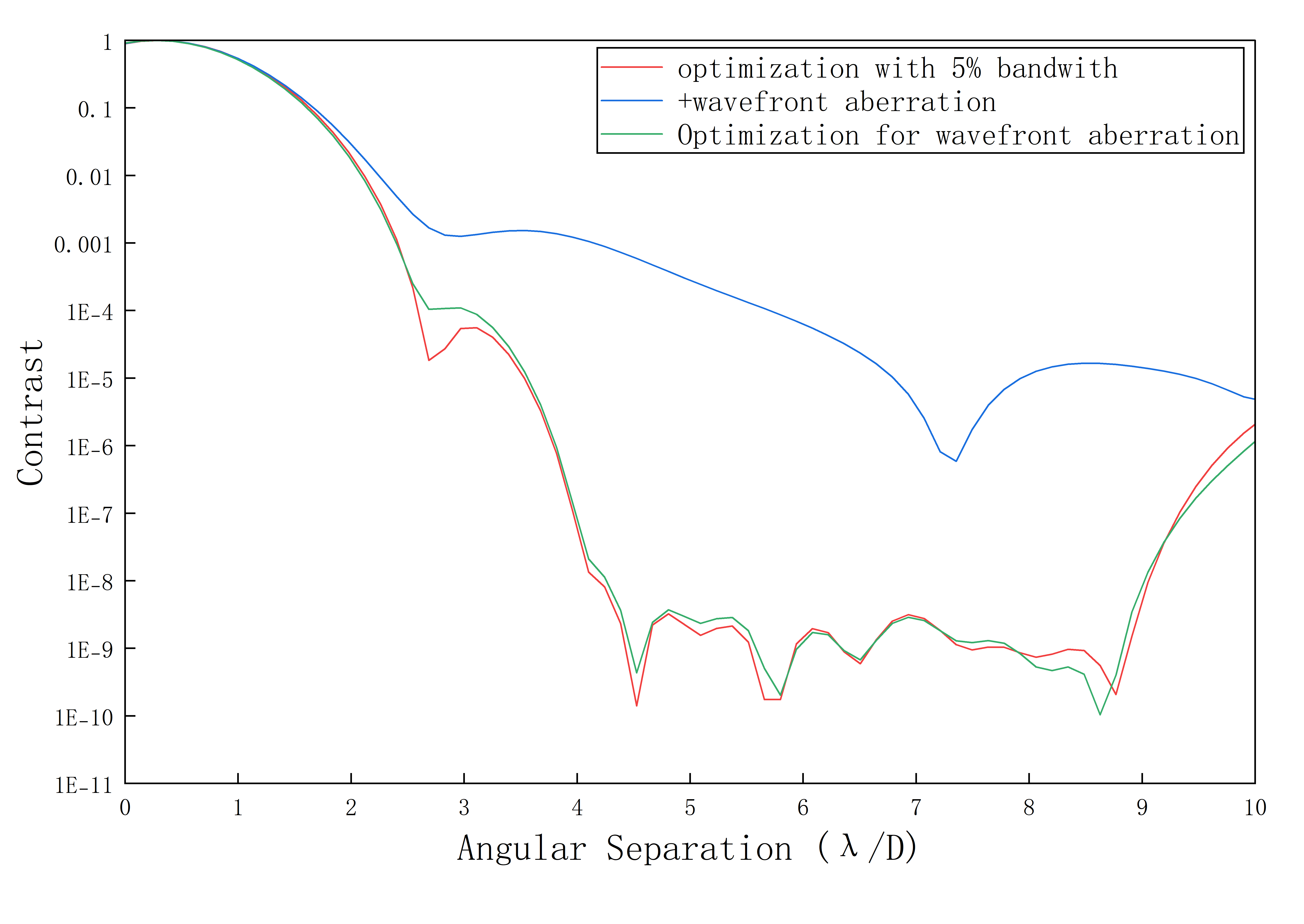}
		\vspace{2mm} 
		\textbf{(a)} 
	\end{minipage}
	\quad
	\begin{minipage}[b]{0.48\columnwidth}
		\centering
		\includegraphics[width=\textwidth]{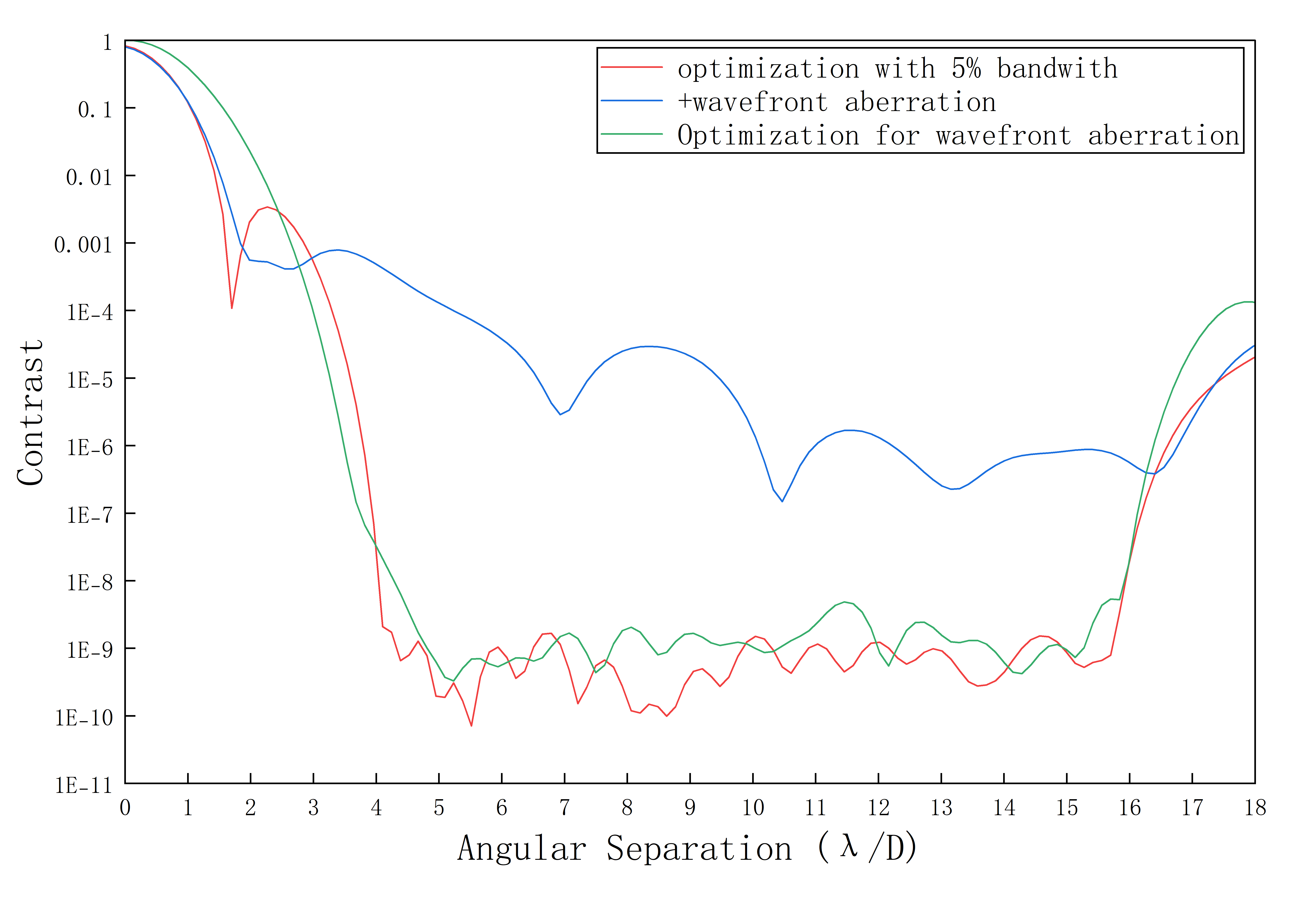}
		\vspace{2mm} 
		\textbf{(b)} 
	\end{minipage}
	
	\caption{Contrast curve of PSF after optimization with system wavefront aberration. (a) In the $4-9\,\lambda/D$ optimization range. (b) In the $4-16\,\lambda/D$ optimization range. Red lines are the optimized results from Section 3.2, blue lines are deteriorated outcomes after wavefront aberrations introduction and green lines are the optimized results after phase correction.}
	\label{fig:wavefront_contrast_curves}
\end{figure}
Before optimization, we first measure the initial contrast with the wavefront aberrations. As a result, the overall contrast have dropped by at least three orders of magnitude compared with Section 3.2. The average contrast are $1.64 \times 10^{-4}$ in the $4-9\,\lambda/D$ region and $3.31 \times 10^{-5}$ in the $4-16\,\lambda/D$ region. 

We perform the same optimization strategies for both the $4-9\,\lambda/D$ full circular and the $4-16\,\lambda/D$ half-circular region, respectively. The optimized results are shown in Fig.~\ref{fig:wavefront_psf_results}, contrast curves compared with the ideal-case conclusions in Section 3.2 are shown in Fig.~\ref{fig:wavefront_contrast_curves}. The contrast loss caused by aberrations has been well compensated, the average contrast in the $4-9\,\lambda/D$ region is $2.42\times 10^{-9}$, and in the $4-16\,\lambda/D$ region is $2.09\times 10^{-9}$. This indicates that in the case of practical wavefront aberrations, the present amplitude apodization and phase correction scheme can still suppress the energy in the dark area, maintain an average contrast on the order of $10^{-9}$ that is sufficient for exoplanet detection. 

Anyway, the average contrast on the order of $10^{-9}$ confirms the scheme’s engineering effectiveness with practical system wavefront aberrations.

\section{Discussion}
\label{sect:discussion}
This study proposes a high-contrast imaging coronagraph based on a combination of pupil apodization and phase correction, addresses the core challenge of balancing contrast performance, bandwidth adaptability, practical system wavefront aberrations and manufacturing feasibility.

These results meet the basic contrast requirements for direct imaging of exoplanets. Despite promising performance, the scheme has several limitations. Most telescopes at present use segmented-mirror or on-axis design rather than off-axis design. Central obstruction and spider structures will introduce severe diffraction, which will significantly affect the imaging performance of the coronagraph. In subsequent research, we will consider redesigning the filter structure and phase correction to overcome this problem. The simulation only incorporates static wavefront aberrations, so dynamic perturbations are necessary in our future study. 

Although the proposed modulation scheme achieves a stable average contrast on the order of $10^{-9}$ by correcting static aberrations, the residual noise that dominantly composed of quasi-static aberrations from optical path requires further actions. To address this problem, we will add post-processing techniques and we propose to use the Reference Differential Imaging (RDI) method. We plan to use the images captured in the laboratory as reference images, due to the movement of the equipment and other factors, the wavefront phase undergoes dynamic changes over a period of time. We plan to construct a model related to the speckle background by applying the singular value decomposition (SVD) technique to these images, we can reconstruct and remove the quasi-static noise in the target image. The technique has been applied in the current space program of CPI-C on Chinese Space Station Survey Telescope (CSST) (\citealt{10.1088/1674-4527/ae4a04,Bao_2026}), and may be used in the next generation space programs. However, a single detection method is always limited. To comprehensively determine the various parameters of a planet， such as true mass, three-dimensional orbit, and atmospheric composition， requires the synergistic combination of multiple detection methods. Future space missions, including the astrometry CHES and direct imaging facilities like HWO (\citealt{Ji_2022,yg03,WOS:001695101000001}), will provide complementary data that break inclination degeneracies, constrain planet–disk interactions, and enable biosignature searches. Through coordinated data modeling and planning, it might be possible to combine our current research results with these upcoming tasks. Such integration could help improve the determination of planetary parameters and the assessment of habitability. Therefore, achieving the required contrast of $10^{-10}$ for direct observation of Earth-like planets seems feasible in the future.
\section{Conclusions}
\label{sect:conclusion}

This study proposes a pupil apodization and phase corrections scheme to solve the problem of high-contrast imaging. We have solved problems of contrast performance, bandwidth adaptability, and manufacturing feasibility. Numerical simulations confirm that the scheme contrast achieves an average contrast on the order of $10^{-9}$  under ideal monochromatic conditions, maintains the level in a 5\% bandwidth, and retains it with practical wavefront aberrations.

We design an amplitude and phase optimization plan. The 48-rings step-transmission pupil apodization scheme is employed to suppress the circular aperture diffraction effect and the 32×32 units DM refines phase correction by SQP algorithm. This strategy balances high contrast, bandwidth stability, and manufacturing feasibility, proposes a new scheme and enables us to detect faint Earth-like planet signals.
This study suggests a feasible solution in response to achieving high-contrast imaging in specific visible bandwidth with manufacture friendly pupil-modulated coronagraph. This scheme presents an idea for the design of coronagraphs and makes contribute to the goal of detecting Earth-like planets in habitable zones.

\begin{acknowledgements}
This research was supported by the China Manned Space Project (grants nos. CMS-CSST-201906, CMS-CSST-2025-A18, CMS-CSST-2025-A17) and the National Natural Science Foundation of China (grants nos.11827804 and U2031210).
\end{acknowledgements}

\section*{Declaration of competing interests}
The authors declare no competing interests.

\appendix                  

\bibliographystyle{raa}
\bibliography{bibtex}

\label{lastpage}

\end{document}